\documentclass[10pt,superscriptaddress,
aps,
prl,
twocolumn,
showpacs,
nofootinbib,
longbibliography,
notitlepage,
floatfix]{revtex4-2}

\usepackage{float}

\usepackage{mathtools}
\usepackage{amsbsy}
\usepackage{amstext}
\usepackage{amsmath}
\usepackage{amssymb}
\usepackage{txfonts}
\usepackage{color}
\usepackage{graphicx}
\usepackage{wrapfig}

\usepackage[normalem]{ulem}
\usepackage{physics}
\usepackage{bbold}
\usepackage{cancel}

\usepackage[version=4]{mhchem} 
\usepackage{xcolor} 
\usepackage{multirow} 
\usepackage[caption=false]{subfig}

\usepackage[unicode=true,pdfusetitle,
 bookmarks=false,
 breaklinks=true,
 pdfborder={0 0 1},
 backref=false,
 colorlinks=true, linkcolor=black, urlcolor=black, citecolor=black, filecolor=black]
 {hyperref}

\hypersetup{
 bookmarksnumbered=false,
 bookmarksopen=false}

\makeatletter

\@ifundefined{textcolor}{}{
 \definecolor{BLACK}{gray}{0}
 \definecolor{WHITE}{gray}{1}
 \definecolor{RED}{rgb}{1,0,0}
 \definecolor{GREEN}{rgb}{0,0.7,0}
 \definecolor{BLUE}{rgb}{0,0,1}
 \definecolor{CYAN}{cmyk}{1,0,0,0}
 \definecolor{MAGENTA}{cmyk}{0,1,0,0}
 \definecolor{YELLOW}{cmyk}{0,0,1,0}
}

\newcommand{\beq}{\begin{equation}}
\newcommand{\eeq}{\end{equation}}
\newcommand{\beqa}{\begin{eqnarray}}
\newcommand{\eeqa}{\end{eqnarray}}

\let\origaddcontentsline\addcontentsline
\newcommand{\suppressTOC}{\let\addcontentsline\@gobblethree}
\newcommand{\restoreTOC}{\let\addcontentsline\origaddcontentsline}

\makeatother
\usepackage{xurl}
\usepackage{needspace}

\DeclareSymbolFontAlphabet{\SupplementMathbb}{AMSb}

\begin{document}
\let\SupplementAuthor\author
\let\SupplementAffiliation\affiliation

\raggedbottom
\renewcommand{\topfraction}{0.98}
\renewcommand{\dbltopfraction}{0.98}
\renewcommand{\textfraction}{0.02}
\renewcommand{\floatpagefraction}{0.85}
\renewcommand{\dblfloatpagefraction}{0.85}

\title{All-Optical NV-Center Magnetometry for Power Transformer Diagnostics}

\author{Fernando Hidalgo}
\affiliation{EHU Quantum Center, University of the Basque Country UPV/EHU, Bilbao, Spain}
\affiliation{\mbox{Electronic Technology Department, Universidad Carlos III de Madrid, Avda. Universidad 30, 28911, Leganés (Madrid), Spain}}

\author{Oliver T. Whaites}
\affiliation{EHU Quantum Center, University of the Basque Country UPV/EHU, Bilbao, Spain}
\affiliation{Department of Physical Chemistry, University of the Basque Country UPV/EHU, Apartado 644, 48080 Bilbao, Spain}

\author{Ricardo Puebla}
\affiliation{\mbox{Department of Physics, Universidad Carlos III de Madrid, Avda. de la Universidad 30, Leganés 28911 Madrid, Spain}}

\author{Erik Torrontegui}
\affiliation{\mbox{Department of Physics, Universidad Carlos III de Madrid, Avda. de la Universidad 30, Leganés 28911 Madrid, Spain}}

\author{Jorge Casanova}
\affiliation{EHU Quantum Center, University of the Basque Country UPV/EHU, Bilbao, Spain}

\affiliation{Department of Physical Chemistry, University of the Basque Country UPV/EHU, Apartado 644, 48080 Bilbao, Spain}

\author{Pablo Acedo}
\affiliation{EHU Quantum Center, University of the Basque Country UPV/EHU, Bilbao, Spain}
\affiliation{Department of Physics, University of the Basque Country UPV/EHU, Apartado 644, 48080 Bilbao, Spain}
\affiliation{IKERBASQUE, Basque Foundation for Science, 48011 Bilbao, Spain}

\date{\today}

\begin{abstract}
NV centers in diamond have proven useful in the field of quantum sensing of magnetic fields. In power transformers, an all-dielectric probe could complement diagnostics aimed at detecting insulation degradation before partial discharges develop. All-optical sensing techniques often operate over millitesla-scale field ranges around a single feature, whereas the magnetic flux density in a power transformer core can exceed $1\,\mathrm{T}$. In this manuscript, we demonstrate an all-optical NV-based device to measure the magnetic field at the power frequency. Our algorithm reconstructs the field waveform by timing optical landmark crossings in the NV photoluminescence. The excited- and ground-state anticrossings provide such landmarks even during large field excursions, as long as their dips can be resolved in time. Using this approach, we mapped the amplitude of the $50\,\mathrm{Hz}$ magnetic field across the air gap of a laboratory transformer{, measuring values in the tens of millitesla.} The fiber link could thus enable field monitoring near transformer windings without electrical connections at the sensing head.
\end{abstract}
\maketitle

\section{Introduction}

Color centers in solid state, in particular the nitrogen-vacancy (NV) center in diamond, have emerged as a leading platform for quantum sensing \cite{doherty2013,degen2017}. As magnetometers, NV centers combine room-temperature operation, nanometre-to-millimetre sensor volumes, measurement of vector fields, and bandwidth from DC to GHz fields, all with optical addressability \cite{barry2020}. These properties have enabled applications ranging from magnetocardiography \cite{arai2022,yu2024,omar2026} and single-cell magnetic imaging \cite{lesage2013} to small-volume NMR spectroscopy {\cite{glenn2018,smits2026}} and nanoscale imaging of magnetic domains in condensed-matter systems \cite{casola2018,thiel2019,huxter2022}. Increasingly, NV magnetometry is moving beyond controlled laboratory settings toward applied and industrial environments \cite{staacke2020,chatzidrosos2021,hatano2022}, where robustness and ease of integration become as important as raw sensitivity.

Power transformers are one such setting. The leakage field around a winding changes when its turns move or deform, or when current is redistributed within the winding {\cite{huang2024}}. Mapping this field can therefore help identify where a change has occurred, information that is difficult to obtain from terminal measurements alone. This spatial information could complement electrical and thermal diagnostics aimed at detecting insulation degradation before partial discharges develop {\cite{tenbohlen2016,huang2024}}. Acquiring these maps near the windings requires a probe small enough to resolve local variations in the 50 Hz field while keeping the sensing head electrically isolated from the readout. Pickup coils and Hall probes meet the size requirement, but both need conductors at the sensing point. At 50 Hz a small pickup coil also produces a weak voltage because it intercepts little magnetic flux \cite{tumanski2007}. A Hall probe requires contacts to supply current and measure the transverse voltage. Faraday-effect probes offer an optically isolated alternative {\cite{huang2024}}, but their response scales with the magneto-optical interaction length, linking field range to probe size. NV centers combine optical readout with a small sensing volume for both AC and DC fields, although standard protocols such as ODMR and dynamical decoupling require microwave (MW) delivery near the sensor.

\begin{figure}
\centering
\includegraphics[width=1.0\linewidth]{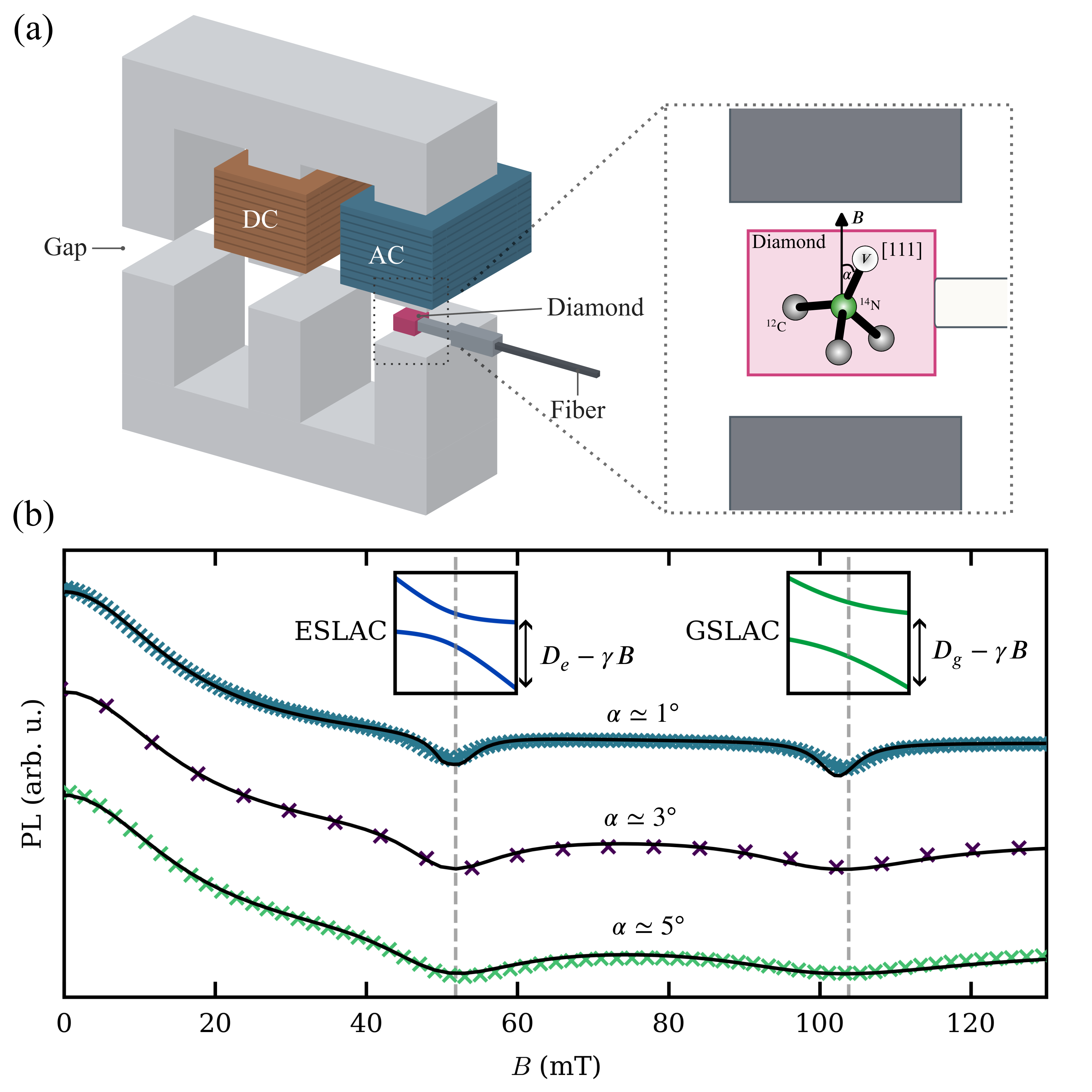}
\caption{(a) A transformer core with two independently driven windings generates the field across its air gap. The AC and DC labels identify the currents applied to the two windings in this experiment. A diamond containing nitrogen-vacancy (NV) centers is mounted on the tip of an optical fiber and placed in the gap, so that optical excitation and photoluminescence (PL) collection both go through the fiber. Inset: magnified view of the diamond between the pole faces, with the field $\mathbf{B}$ shown here near a representative [111] axis. (b) PL as a function of field, $\mathrm{PL}(B)$, for misalignment angles $\alpha \simeq 1^\circ$, $3^\circ$ and $5^\circ$ between $\mathbf{B}$ and the NV axis. Markers are experimental data and solid lines are simulations; traces are offset vertically for clarity. The dips at $B \approx 51.8 \,\mathrm{mT}$ and $B \approx 103.8 \,\mathrm{mT}$ (dashed lines) correspond to the excited- and ground-state level anti-crossings (ESLAC and GSLAC), where the $m_s = 0$ and $m_s = -1$ levels, split by $D_{e,g} - \gamma B$, are mixed by the transverse field component (insets). These field-dependent PL features provide an all-optical, microwave-free readout of $B$.}
\label{fig: Fig1}
\end{figure}

However, recent work has demonstrated that MW control is not essential for NV magnetometry. The NV photoluminescence (PL) is intrinsically spin-dependent, owing to spin-selective intersystem crossing under optical pumping \cite{doherty2013,robledo2011}, and at specific field values magnetically induced mixing of the spin sublevels alters PL without any MW drive {{\cite{epstein2005,tetienne2012,lai2009}}}. Such MW-free magnetometry has been performed at the ground-state level anti-crossing (GSLAC) near 102 mT \cite{wickenbrock2016,rebeirro2024}, and the excited-state level anti-crossing (ESLAC) near 51 mT produces an analogous PL feature \cite{staacke2020,poggiali2017}. Near zero field, cross-relaxation between NV orientations gives rise to a further PL feature \cite{pelletmary2023,dhungel2024ensemble,dhungel2024nano,sengottuvel2025}. {Bayesian inference has been applied to maps of this near-zero-field response to calibrate the NV orientation and then reconstruct the full magnetic field vector~\cite{espinos2026}.} Interactions with other defects can contribute to an additional field-dependent structure {\cite{oort1989,armstrong2010}}. Combined with fiber-coupled designs, in which a single fiber carries excitation to the diamond and returns its PL to remote instrumentation \cite{chatzidrosos2021}, these features allow a sensing head free of electrical and metallic components. {In slope-based microwave-free NV magnetometry, small field changes are detected around a fixed operating point on a single photoluminescence feature, where the response is approximately linear~{\cite{wickenbrock2016}}.} In our transformer gap, the local field sweeps through tens of millitesla during each AC cycle{, well below the core flux densities of about 1.6 T calculated for power-transformer designs~\cite{orosz2020}, yet well beyond the linear range of a single PL feature.}

Here, we show how this large field excursion can be turned into a resource. The NV spin Hamiltonian sets the characteristic fields at which level anti-crossings occur. Rather than biasing the sensor at a fixed operating point, we let the transformer field itself sweep the NV ensemble through these anti-crossings. Each crossing produces a sharp PL feature at a well-defined time within the drive cycle. The timing of these features encodes the amplitude of the alternating field and any offset of the waveform. We determine the crossing times from extrema in the lock-in magnitude or from zero crossings of the residual phase. Once the corresponding photoluminescence features have been identified, their crossing times can be used to reconstruct the local field without a simultaneous reference-probe measurement. This timing-based readout is insensitive to slow drifts in PL intensity as long as the features remain resolvable. Figure \ref{fig: Fig1}(a) shows the fiber-coupled probe in the laboratory transformer gap. The blue winding generates the 50 Hz field we measure. A DC current in the adjacent winding shifts the mean field so the same AC drive can reach different optical landmarks. The transformer supplies the full field at the diamond, so no separate bias magnet is required. We first measure how the ensemble PL changes with field strength and orientation, then compare the optical measurements with Hall readings across drive settings and as a function of position across the edge of the gap. This paves the way for transformer diagnosis with NV centers.

\section{{NV probe and its magnetic-field response}}

Our device consists of a sensing probe with an Element Six DNVB1 diamond mounted on the head, as illustrated in Fig. \ref{fig: Fig1}(a). The diamond has a reported NV concentration of $300\,\mathrm{ppb}$ and is bonded to the optical-fiber ferrule using an optical adhesive. To limit inductive interference, the head is all-dielectric and contains no metallic sensing component. NV excitation is provided by a $100\,\mathrm{mW}$ CNI green diode laser at $520\,\mathrm{nm}$. The laser excitation channel enters the optical circulator and is directed to the sensing head, where the same fiber collects the red PL and a fraction of the green excitation reflected by the diamond. Reflected green is filtered out of the returning signal using a long-pass filter and the remaining transmitted red PL is converted to a photocurrent with a photodiode. The transimpedance amplifier (TIA) converts and amplifies this current into a voltage. To reduce the influence of photon shot noise on the measurement, the acquired voltage from the signal is passed through a HF2LI lock-in amplifier. Since microwave excitation is unnecessary, no microwave conductor or local electronics are required at the sensing head. The circulator, filtering optics, photodiode, TIA and lock-in amplifier can all remain remote from the head, with complete galvanic isolation across the optical connection.

To characterize the field and angular dependence of the PL, we used an electromagnet to sweep the applied field at several probe orientations. Figure~\ref{fig: Fig1}(b) shows the measured PL for three alignments together with the corresponding simulations.

As with previous literature, features in the PL of the NV centers were modeled using the seven level model \cite{tetienne2012,staacke2020}. The model comprises ground-state and excited-state spin-1 manifolds and a seventh, metastable state that mediates intersystem crossing. The zero-field splittings (ZFS) of the ground and excited manifolds are denoted by $D_g$ and $D_e$, respectively, and the local $z$ axis follows the NV symmetry axis, which can be along one of four crystallographic directions. We write the external magnetic field as $\mathbf{B}=B(\cos\beta\sin\alpha\,\mathbf{e}_x+\sin\beta\sin\alpha\,\mathbf{e}_y+\cos\alpha\,\mathbf{e}_z)$, where $\alpha$ is the polar angle from the NV axis in Fig. \ref{fig: Fig1}(a) and $\beta$ is the azimuthal angle. In each of the manifolds $g$ and $e$, the Hamiltonian in frequency units is
\begin{equation}
\hat{H}_{g,e}=D_{g,e}(\hat{S}_{z}^{g,e})^2+\gamma\mathbf{B}\cdot\hat{\mathbf{S}}^{g,e}
\label{eq:nv_hamiltonian}
\end{equation}
with $D_g=2.87\,\mathrm{GHz}$ and $D_e=1.42\,\mathrm{GHz}$. In addition, for simulations the hyperfine coupling to the spin-1 $^{14}\mathrm{N}$ host is included (see supplementary information). Optical excitation transfers population to the excited-state manifold. The system can then return to the ground-state manifold through a spin-conserving radiative transition or decay non-radiatively through the metastable state, producing spin-selective optical pumping \cite{robledo2011}.

The two magnetic field dependent features in the PL are attributed to level anti-crossings (LACs), shown in Fig. \ref{fig: Fig1}(b). Explicitly, due to the ZFS, there is a particular magnetic field where the spin state 0 and $\pm$1 are degenerate in energy. Any small misalignment, $\alpha$, with the NV quantization axis, breaks this degeneracy creating a LAC where the spin states hybridize. This alters the decay rates to the metastable state and reduces the PL rate. In the best-aligned trace of Fig. \ref{fig: Fig1}(b), the dips occur at 51.8 and 103.8 mT, close to the expected ESLAC and GSLAC fields, respectively ($B_\mathrm{LAC} \simeq D_{e,g}/\gamma$). A small tilt of the field away from the selected NV axis broadens both dips but shifts their positions only slightly. Our analysis shows that this shift is quadratic to leading order in the tilt angle (see Supplementary Information). The two dips arise from NV centers whose symmetry axis is nearly parallel to the field. The other three NV orientations contribute to the gradual decrease in PL at high fields.

\begin{figure*}
\centering
\includegraphics[width=1\linewidth]{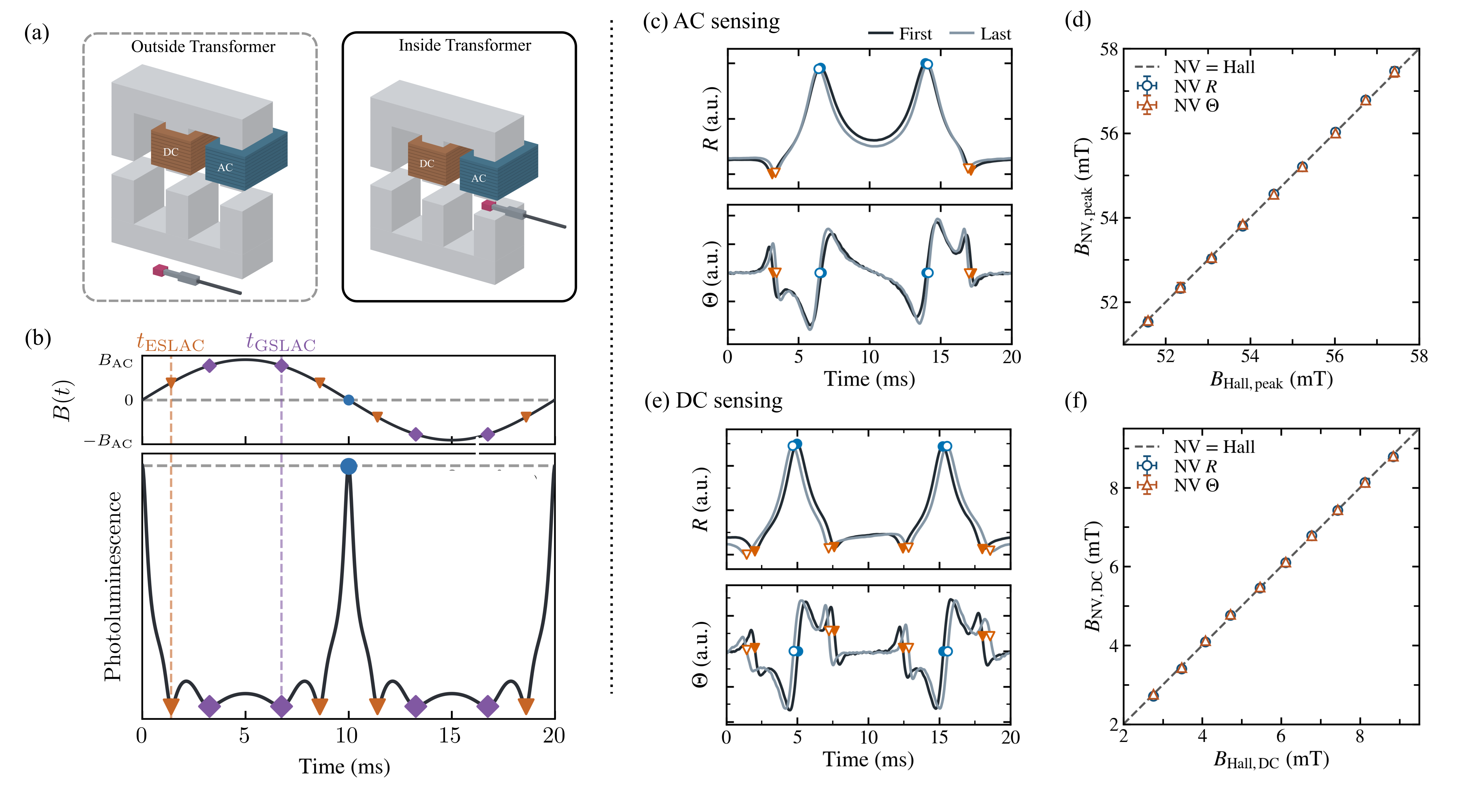}
\caption{Comparisons of AC and DC field measurements with NV centers and a Hall probe. {(a) Sketch of the probe outside (dashed) and within the air gap (solid) of a split core with two independently driven windings.} (b) The upper panel shows one cycle of the simulated 50 Hz field in the gap. The lower panel shows the PL for the same cycle. With no DC offset, the field reverses sign after 10 ms. Opposite fields of equal magnitude give the same PL, so the optical signal repeats every half-cycle. The blue circle marks the PL maximum as the field passes through zero between the two field extrema. Landmark dips in the PL can be seen owing to LAC in the NV excited (orange triangle) and ground (purple diamond) state manifolds which occur at specific times, marked in the field plot. (c,e) Lock-in magnitude $R$ and phase $\Theta$ at the first (black) and last (gray) settings of the AC and DC sweeps, respectively. (d) With the DC winding current fixed at 300 mA, increasing the 50 Hz drive from 8 to 9 V peak-to-peak raised the peak AC field from about 51.5 to 57.5 mT ($\approx 11\%$), as measured by both probes. Hall root mean squared (RMS) readings were converted to peak values for a sinusoid. (f) With the AC field held constant, the DC winding current was increased from 60 to 140 mA. The Hall DC field magnitude rose from 2.76 to 8.84 mT ($\approx 220\%$). For each sweep, we scaled the Hall readings to match both NV readouts by least squares. The DC fit also included an offset. The dashed lines mark equal readings on this scale ($\mathrm{NV}=\mathrm{Hall}$). For $R$ and $\Theta$, Pearson's $r$ was 0.99996 and 0.99994, respectively, in (d), and 0.99985 and 0.99988, respectively, in (f).}
\label{fig: Fig2}
\end{figure*}

{We used a seven-level optical cycle{ model~\cite{tetienne2012}}, implemented with a Lindblad master equation as described in the Supplementary Information, to simulate the PL for each of the four NV orientations.} The ensemble response was obtained by summing the four simulated signals. Fitting this sum to the three measured curves in Fig. \ref{fig: Fig1}(b) gave angles of approximately $1^\circ$, $3^\circ$ and $5^\circ$ between the magnetic field and the nearest NV axis. Details of this fitting can be found in the supplementary information.

\section{{Reconstructing AC and DC fields from optical landmark timing}}

The sensing head of the probe is introduced into the $7\,\mathrm{mm}$ transformer gap between the two halves of the split transformer core, illustrated in Fig. \ref{fig: Fig2}(a). An audio amplifier drives the winding on the probe arm at 50 Hz to generate the field we measure. A DC supply drives the adjacent winding. By changing the DC current we can bring one crest to an anticrossing that the AC drive alone cannot reach. Outside the gap, the PL is constant when the transformer field drops to zero. Within the gap, the core guides the flux from both windings along a common axis. Given the sinusoidal drive and the steady offset, we express the field as $\mathbf{B}(t) = B(t) \hat{\mathbf{n}}$ where
\begin{equation}
B(t)=B_{\mathrm{DC}} + B_{\mathrm{AC}}\sin(2\pi f t + \phi),
\label{eq:waveform}
\end{equation}
is the field along a fixed axis $\hat{\mathbf{n}} = (\cos\beta\sin\alpha,\,\sin\beta\sin\alpha,\,\cos\alpha)$ with an AC field of frequency $f \mathrel{=} 50\,\mathrm{Hz}$ and phase $\phi$.

Each field cycle sweeps the interval $[B_{\mathrm{DC}}-B_{\mathrm{AC}},\,B_{\mathrm{DC}} + B_{\mathrm{AC}}]$ across the
PL curves. If the field direction is only slightly misaligned with one NV axis, and the magnetic field interval allows it, the PL will periodically pass through LACs. This is displayed in Fig.\ref{fig: Fig2}(b). On each sweep through an anticrossing, the PL dips as the field passes through the landmark. When the field changes sign, the peak at zero field provides a further landmark. For a sinusoidal drive, its position in the sequence of peaks and dips helps identify the anticrossings on the rising and falling parts of the waveform in each half-cycle. The PL is an even function of the magnetic field. With no DC offset, the positive and negative half-cycles produce the same PL trace. The PL therefore repeats at twice the drive frequency, as in Fig. \ref{fig: Fig2}(b). With a DC offset, the two half-cycles reach different field magnitudes and the PL repeats with the full field period. Each anticrossing dip occurs when the field reaches the corresponding signed landmark value at a time that satisfies
\begin{equation}
B_{\mathrm{DC}} + B_{\mathrm{AC}}\sin(2\pi f t_\mathrm{LAC} + \phi)= B_\mathrm{LAC}.
\end{equation}
The timings of ESLAC and GSLAC are marked in Fig. \ref{fig: Fig2}(b). Hence, extracting the timing between identical and different landmarks in the PL can determine which events occur and when they occur allowing the external magnetic field to be reconstructed as follows. Consequently, the AC and DC components can be measured. Each PL landmark occurs at a time $t_j$ when the total field $B(t)$ crosses a fixed anti-crossing field $\pm B_{\mathrm{LAC}}$ or the field zero $B = 0$. The PL events with a known field value $b_j$ supply a constraint on the waveform of the external magnetic field,
\begin{equation}
b_j = d + u\sin(2\pi f t_j) + v\cos(2\pi f t_j),
\end{equation}
where $d = B_{\mathrm{DC}}$, $u = B_{\mathrm{AC}}\cos\phi$ and $v = B_{\mathrm{AC}}\sin\phi$, such that $\sqrt{u^2 + v^2} = B_{\mathrm{AC}}$. With these events and a predetermined frequency, the signal can be fully reconstructed provided that at least three events are accurately identified, with at least one anti-crossing event ($b_j \neq 0$) to fix the field scale.

We record the time-dependent PL signal with a lock-in amplifier whose reference frequency is set to the drive frequency $f$ (50 Hz). A low pass filter is used such that the high frequency noise is filtered out, but the readout retains the temporal structure within each $50\,\mathrm{Hz}$ field cycle. From the lock-in quadratures $X$ and $Y$, we define the complex readout as $Z = X + iY$, such that the lock-in amplitude and phase are
\begin{equation}
R=|Z|,\qquad {\displaystyle\Theta=\operatorname{unwrap}_{t}[\arg Z]+\omega_{\mathrm{ref}}t-\phi_0,}
\end{equation}
where $\omega_{\mathrm{ref}}$ is the reference angular frequency and $\phi_0$ a constant phase offset. As the field crosses a PL feature, the detector voltage changes and produces the corresponding structure in $R$ and $\Theta$. For the negative-frequency mixer convention, unwrapping the phase in time and adding $\omega_{\mathrm{ref}}t$ removes the reference rotation. More details are provided in the supplementary information.

Figure \ref{fig: Fig2}(c) and (e) show how the temporal traces of the lock-in magnitude $R$ and phase $\Theta$ change with the AC amplitude and DC offset, respectively. For $B_{\mathrm{DC}} = 0$, the two crossings in each half-cycle lie symmetrically about the field extrema. Increasing $B_{\mathrm{AC}}$, as in Fig. \ref{fig: Fig2}(c), moves each pair of crossings apart, while the sweep rate at the crossing, $|\dot{B}|$, increases and so the features also sharpen. The DC offset in Fig. \ref{fig: Fig2}(e) instead breaks the symmetry between half-cycles. For $B_{\mathrm{DC}} > 0$, the crossings of $+B_{\mathrm{LAC}}$ move apart while those of $-B_{\mathrm{LAC}}$ move together, so features in the two half-cycles shift in opposite directions. A separate data processing layer uses these two effects on the PL landmark timings to fully reconstruct the transformer field.

Across the four traces in Figs. \ref{fig: Fig2}(c) and \ref{fig: Fig2}(e), the largest reconstructed value of $\max_t |B(t)| = |B_{\mathrm{DC}}| + B_{\mathrm{AC,peak}}$ was 77.9 mT, below the GSLAC field of 103.8 mT. For a positive DC offset, only the positive crest reaches the GSLAC when $B_{\mathrm{DC}} + B_{\mathrm{AC}} \geq B_{\mathrm{GSLAC}} > B_{\mathrm{AC}} - B_{\mathrm{DC}}$ (see Supplemental Fig.~S3). Moreover, since $(B_{\mathrm{DC}}, \phi) \to (-B_{\mathrm{DC}}, \phi + \pi)$ only reverses the sign of $B(t)$, an even PL response leaves a global polarity ambiguity, and the DC result is reported as $|B_{\mathrm{DC}}|$ unless a separate polarity reference is available.

To test the field sensing capability of the probe, the AC and DC field magnitudes were varied by altering the drive applied to the respective windings of the transformer. In Fig. \ref{fig: Fig2}(d) and (f), the field values extracted from the NV response are compared with simultaneous Hall-probe measurements for the AC amplitude and DC offset, respectively. The NV measurements track the variation in the Hall readings over both sweeps.

\section{{Spatial field profiles and sensor noise}}

\begin{figure}
\centering
\includegraphics[width=1\linewidth]{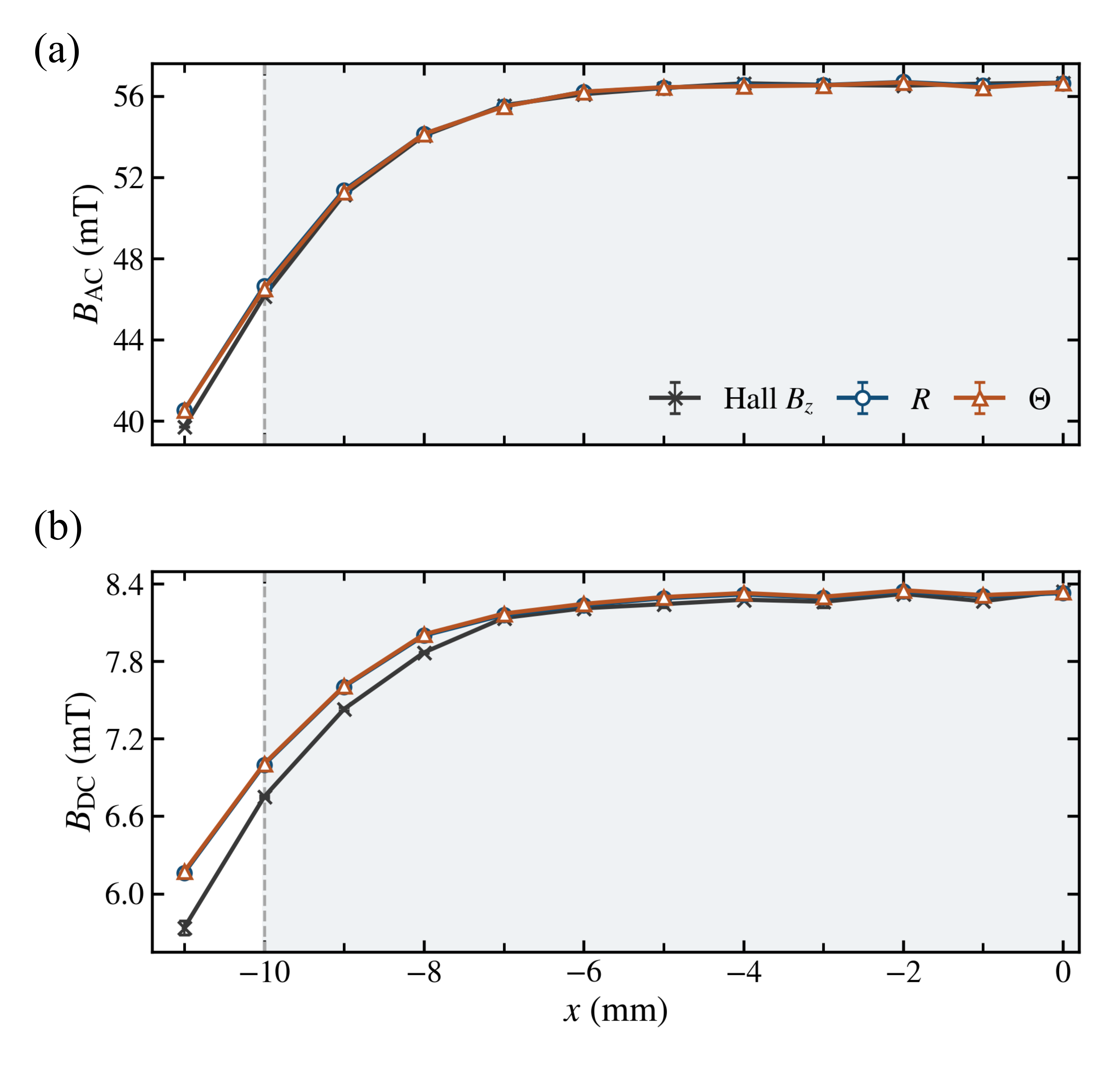}
\caption{Field profile across the edge of the core gap. (a) {AC amplitude} $B_{\mathrm{AC}}$ and (b) DC field $B_{\mathrm{DC}}$ as a function of the nominal sensor position $x$, measured with the NV sensor using the lock-in amplitude $R$ (circles) and phase $\theta$ (triangles), and compared with the axial component $B_z$ from a Hall probe at the same positions (crosses). The shaded region indicates positions inside the gap. The dashed line at $x=-10$~mm marks the lateral edge of the iron core. Inside the gap, the NV and Hall values agree for both components. Near this edge, the NV measurement of the DC offset exceeds the axial Hall reading. {The two profiles were recorded in separate scans, with a DC bias in (a) and an AC drive in (b).}}
\label{fig: fig3}
\end{figure}

Following this, the spatial dependence of the AC and DC field magnitudes were measured by scanning the sensing head through the transformer gap, which spans $-10 \leq x \leq 10\,\mathrm{mm}$, in $1\,\mathrm{mm}$ steps from the center at $x = 0$ to the fringe at $x = -11\,\mathrm{mm}$. The reconstruction assumes that the AC and DC contributions are collinear at the sensing position, so that both project onto a common axis that is fixed relative to the crystal during each measurement, although the signed field may reverse along it. This assumption is well satisfied inside the gap, but near its edges the local field direction can rotate even with fixed head orientation.

Figure \ref{fig: fig3} compares the field reconstruction of the NV probe with the Hall $B_z$ profile. For this, the AC and DC profiles were acquired separately with drive settings chosen for long-term field stability. At $x=-11\,\mathrm{mm}$ in the AC scan, the AC amplitude was approximately $40.5\,\mathrm{mT}$, however, the total field still crosses the ESLAC twice per cycle due to a DC bias which shifts the oscillation.

The DC profiles separate most clearly near the lateral edge of the iron core on the negative-$x$ side. The two NV readouts agree closely with the axial Hall reading at the center and both exceed it at $x=-11\,\mathrm{mm}$. From the center to $x=-11\,\mathrm{mm}$, the DC magnitude fell by 31.2\% in the Hall readings and by 26.0\% in both NV readouts. The Hall probe measures only the field component along its sensing axis. For small misalignments, the NV probe measures the local field magnitude to first order. If the field tilts away from the Hall axis near the edge, the Hall reading can therefore fall more steeply than the NV reading. We scanned the gap on the arm carrying the 50 Hz winding. Moving from the center toward the negative-$x$ edge brings the probe closer to the DC winding on the adjacent arm. This proximity contributes to the asymmetry of the DC field profile. The $1\,\mathrm{mm}$ scan step reveals the changing profile between adjacent positions. The intrinsic spatial resolution also depends on the illuminated volume, positioning uncertainty and spatial averaging of the probe.

\begin{figure}
\centering
\includegraphics[width=1\linewidth]{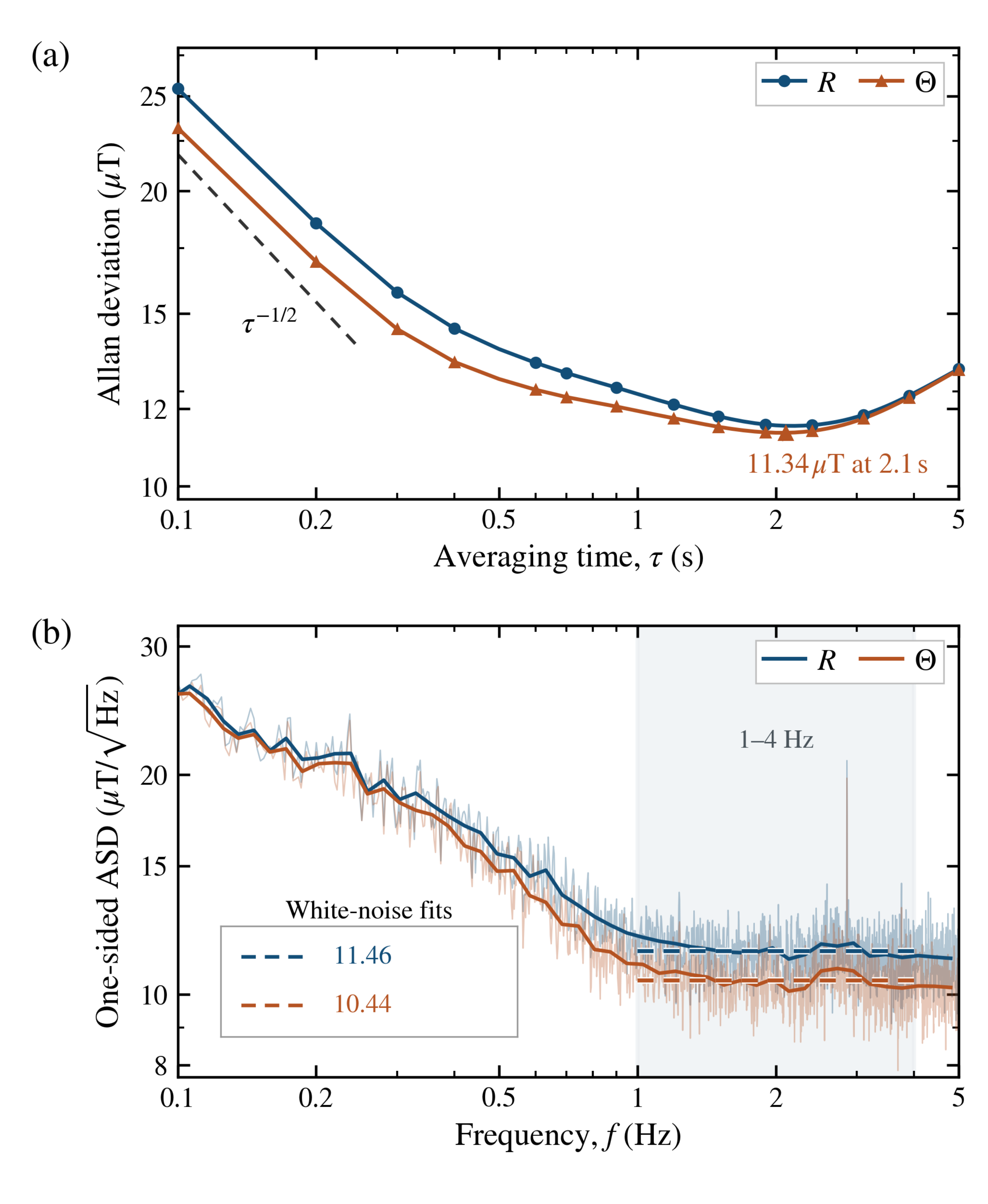}
\caption{Stability and noise of the NV probe in the AC measurement. Both panels use ESLAC crossings alone to track fluctuations in the RMS amplitude of the 50 Hz magnetic field, excluding the DC offset. (a) Overlapping Allan deviation of the field estimates from $R$ and $\Theta$ for averaging times up to $5\,\mathrm{s}$. For white noise, the Allan deviation decreases as $\tau^{-1/2}$ (dashed guide). (b) One-sided amplitude spectral density (ASD) of the same estimates. The horizontal fits give the white-noise levels in the shaded $1$--$4\,\mathrm{Hz}$ band (values in inset).}
\label{fig: Fig4}
\end{figure}

We use the overlapping Allan deviation to quantify the stability of the root mean squared (RMS) amplitude of the 50 Hz magnetic field as a function of averaging time. This amplitude excludes the DC offset. At each averaging time $\tau$, this statistic compares the mean field amplitudes in adjacent intervals of duration $\tau$. The Supplementary Information gives the definition and plots the Allan deviations over the full range of averaging times, including those beyond $5\,\mathrm{s}$.

Figure \ref{fig: Fig4}(a) shows that averaging initially improves the precision of both readouts. Both curves reach a minimum near $2\,\mathrm{s}$ and rise slightly towards $5\,\mathrm{s}$. The lowest displayed value is $11.34\,\mu\mathrm{T}$ at $2.1\,\mathrm{s}$ for the phase readout. The long-time rise reflects systematic variations that have yet to be fully characterized.

Figure \ref{fig: Fig4}(b) shows the spectrum of fluctuations in the RMS amplitude of the 50 Hz magnetic field. The one-sided amplitude spectral density (ASD), expressed in $\mathrm{T}/\sqrt{\mathrm{Hz}}$, is the square root of the one-sided power spectral density of the measured field amplitudes. We estimated this spectrum by dividing the series of amplitude estimates into overlapping, windowed segments and averaging their power spectra (Welch's method)~{\cite{welch1967}}. The optical signal is sampled many times within each $100\,\mathrm{ms}$ record. Each record yields one RMS amplitude estimate, giving an update rate of $10\,\mathrm{Hz}$ and a Nyquist frequency of $5\,\mathrm{Hz}$ for the amplitude series. In the $1$--$4\,\mathrm{Hz}$ band of amplitude fluctuations, the fitted white-noise ASD levels are $11.46\,\mu\mathrm{T}/\sqrt{\mathrm{Hz}}$ for $R$ and $10.44\,\mu\mathrm{T}/\sqrt{\mathrm{Hz}}$ for $\Theta$.

For white field noise with constant one-sided power spectral density $S_0$ in $\mathrm{T}^2/\mathrm{Hz}$, the Allan deviation, denoted $\sigma_B(\tau)$, satisfies {\cite{riley2008}}
\begin{equation}
\sigma_B(\tau)=\sqrt{\frac{S_0}{2\tau}},\qquad
\sigma_B(\tau)\sqrt{\tau}=\frac{\sqrt{S_0}}{\sqrt{2}}.
\label{eq:white}
\end{equation}
Hence, the quantity $\sigma_B\sqrt{\tau}$ differs by a factor of $\sqrt{2}$ from the one-sided ASD. We note that this relation only applies within a white-noise regime and with compatible bandwidth and averaging definitions and it should not be imposed at an arbitrary Allan minimum. The low-frequency excess in Fig.~\ref{fig: Fig4}(b) is consistent with the loss of continued averaging improvement in Fig. \ref{fig: Fig4}(a).

{For DC, the median ASD over $1$--$4\,\mathrm{Hz}$ was $11.2\,\mu\mathrm{T}/\sqrt{\mathrm{Hz}}$ for phase and $12.1\,\mu\mathrm{T}/\sqrt{\mathrm{Hz}}$ for magnitude using only the LACs. The lowest DC Allan deviation was $5.75\,\mu\mathrm{T}$ at $29.4\,\mathrm{s}$, obtained from the magnitude readout with the zero-field landmark included (Supplementary Information).}

\section{\texorpdfstring{{Conclusions}}{Conclusions}}

By timing the crossings of identifiable optical landmarks, the fiber-coupled NV probe recovered the local AC amplitude and DC offset magnitude in the 7 mm transformer gap. We demonstrated simultaneous real-time monitoring of the local AC field amplitude and the magnitude of the DC offset. Each 100 ms optical record provides a measurement of both quantities when enough landmarks are resolved, giving an update rate of 10 Hz.

For the measurements here, an averaging time of 1 s was sufficient to resolve sub-millitesla changes against the tens of millitesla measured in the gap, giving an Allan deviation of about 12--13~$\mu$T for the RMS amplitude of the 50 Hz magnetic field. For longer averaging times, fluctuations in the excitation field limited further gains in precision with both the NV probe and the Hall probe. Time-varying distortion in the output of the AMP30 audio amplifier is a likely major contributor. Its share of the observed fluctuations has yet to be quantified.

Moreover, our probe used a millimetre-scale Element Six DNV-B1 diamond with $\{100\}$-polished major faces. A smaller diamond on a narrower ferrule would allow the probe to enter tighter gaps and could reduce spatial averaging near the lateral edge of the iron core, where the field varies across the sensing volume. The local field excursion determines which anti-crossings are reached during a cycle. As demonstrated in Fig. \ref{fig: Fig1}(b), for a given crossing, the angle between the field and the selected NV axis affects the width of the photoluminescence dip and thus how precisely the crossing can be timed. In a future probe, a diamond cut with a (111) face will provide a direct reference for alignment, since the face normal lies along one NV axis.

A larger AC amplitude sweeps the field through each anticrossing faster, shortening the PL dip. Shorter dips require faster sampling, and the same uncertainty in the crossing time translates into a larger field uncertainty.

Our all-dielectric optical probe resolved local AC and DC fields inside a transformer gap with complete galvanic isolation. This approach provides a way to monitor local field changes in high-voltage power transformers while keeping the readout electronics remote.

{A single fiber delivers excitation light and collects photoluminescence, keeping the detector remote and the head free of electrical leads and microwave drive. The NV spin Hamiltonian sets the characteristic field of each anticrossing. As long as the corresponding dip remains resolvable, its crossing time provides a field reference that is insensitive to slow drifts in photoluminescence intensity. The optical link provides complete galvanic isolation between the all-dielectric sensing head and the readout electronics, making the probe suitable for applications that require the measurement location to remain free of electrical connections, electronic circuitry and metallic components.}

\section*{{Acknowledgments}}
{We} thank Oihane Abarrategi Ranero and José Manuel Guerrero Granados of the Bilbao School of Engineering, University of the Basque Country (UPV/EHU), for lending the transformers used in this work. {We} also thank Cartek for its support.

{F. H. and P. A. acknowledge support for this work from} the Basque Government through the NEMEA project (KK-2026/00112) and {from} Ikerbasque. {F. H. acknowledges support from the Spanish Ministry of Science, Innovation and Universities through the Formación de Profesorado Universitario (FPU) programme (FPU24/04142).}

J. C. and O. T. W. acknowledge the support of the European Union’s Horizon Europe research and innovation programme under Grant Agreement No. 101135742 (QUENCH). J. C. acknowledges support from the Agencia Estatal de Investigación through the project Modelizado, Optimización, y Esquemas de Magnetometría en Centros de Color (PID2024-161371NB-C21) 
and from the Basque Government under Grant No. IT1887-26.

{R. P. and E. T. acknowledge financial support through the DIREQT research project CJU-010200-2026-3 (Next Generation EU), EQA under project ID 101298535 (EU-Digital), and from the Spanish Government via the project PID2021-126694NA-C22 (MCIU/AEI/FEDER, EU) and project TSI-069100-2023-8 (Perte Chip-NextGenerationEU). R. P. and E. T. also acknowledge the Ramón y Cajal research fellowships (RYC2023-044095-I and RYC2020-030060-I).}

\section*{Conflict of Interest}
F. H., J. C. and P. A. are named inventors on patent application No.~EP25383543, which relates to the magnetic field sensor described in this article.

\onecolumngrid
\clearpage
\makeatletter
\frontmatter@init
\let\author\SupplementAuthor
\let\affiliation\SupplementAffiliation
\let\maketitle\frontmatter@maketitle
\def\title@column#1{\minipagefootnote@init#1\minipagefootnote@foot}
\let\@date\@empty
\makeatother
\setcounter{section}{0}
\setcounter{figure}{0}
\setcounter{table}{0}
\setcounter{equation}{0}
\setcounter{footnote}{0}
\renewcommand{\theHsection}{supp.\arabic{section}}
\renewcommand{\theHfigure}{supp.\arabic{figure}}
\renewcommand{\theHtable}{supp.\arabic{table}}
\renewcommand{\theHequation}{supp.\arabic{equation}}
\hypersetup{hidelinks}
\let\mathbb\SupplementMathbb
\graphicspath{{./}{figuras/diagramas/}{figures/}{figuras/}}

\renewcommand{\thesection}{S\arabic{section}}
\renewcommand{\thefigure}{S\arabic{figure}}
\renewcommand{\thetable}{S\arabic{table}}
\renewcommand{\theequation}{S\arabic{equation}}
\setcounter{secnumdepth}{3}
\colorlet{RED}{red}\colorlet{BLUE}{red}
\raggedbottom
\setlength{\intextsep}{10pt plus 2pt minus 2pt}
\title{Supplemental Material for\texorpdfstring{\\}{ }All-Optical NV-Center Magnetometry for Power Transformer Diagnostics}
\author{Fernando Hidalgo}
\affiliation{EHU Quantum Center, University of the Basque Country UPV/EHU, Bilbao, Spain}
\affiliation{\mbox{Electronic Technology Department, Universidad Carlos III de Madrid, Avda. Universidad 30, 28911, Leganés (Madrid), Spain}}

\author{Oliver T. Whaites}
\affiliation{EHU Quantum Center, University of the Basque Country UPV/EHU, Bilbao, Spain}
\affiliation{Department of Physical Chemistry, University of the Basque Country UPV/EHU, Apartado 644, 48080 Bilbao, Spain}

\author{Ricardo Puebla}
\affiliation{\mbox{Department of Physics, Universidad Carlos III de Madrid, Avda. de la Universidad 30, Leganés 28911 Madrid, Spain}}

\author{Erik Torrontegui}
\affiliation{\mbox{Department of Physics, Universidad Carlos III de Madrid, Avda. de la Universidad 30, Leganés 28911 Madrid, Spain}}

\author{Jorge Casanova}
\affiliation{EHU Quantum Center, University of the Basque Country UPV/EHU, Bilbao, Spain}

\affiliation{Department of Physical Chemistry, University of the Basque Country UPV/EHU, Apartado 644, 48080 Bilbao, Spain}

\author{Pablo Acedo}
\affiliation{EHU Quantum Center, University of the Basque Country UPV/EHU, Bilbao, Spain}
\affiliation{Department of Physics, University of the Basque Country UPV/EHU, Apartado 644, 48080 Bilbao, Spain}
\affiliation{IKERBASQUE, Basque Foundation for Science, 48011 Bilbao, Spain}
\begingroup
\let\ArticleLabel\label
\renewcommand{\label}[1]{\ArticleLabel{si-#1}}
\maketitle
\endgroup
\makeatletter
\@specialpagefalse
\makeatother

\section{Experimental setup}

\begin{figure*}[h!]
 \centering
 \includegraphics[width=\textwidth]{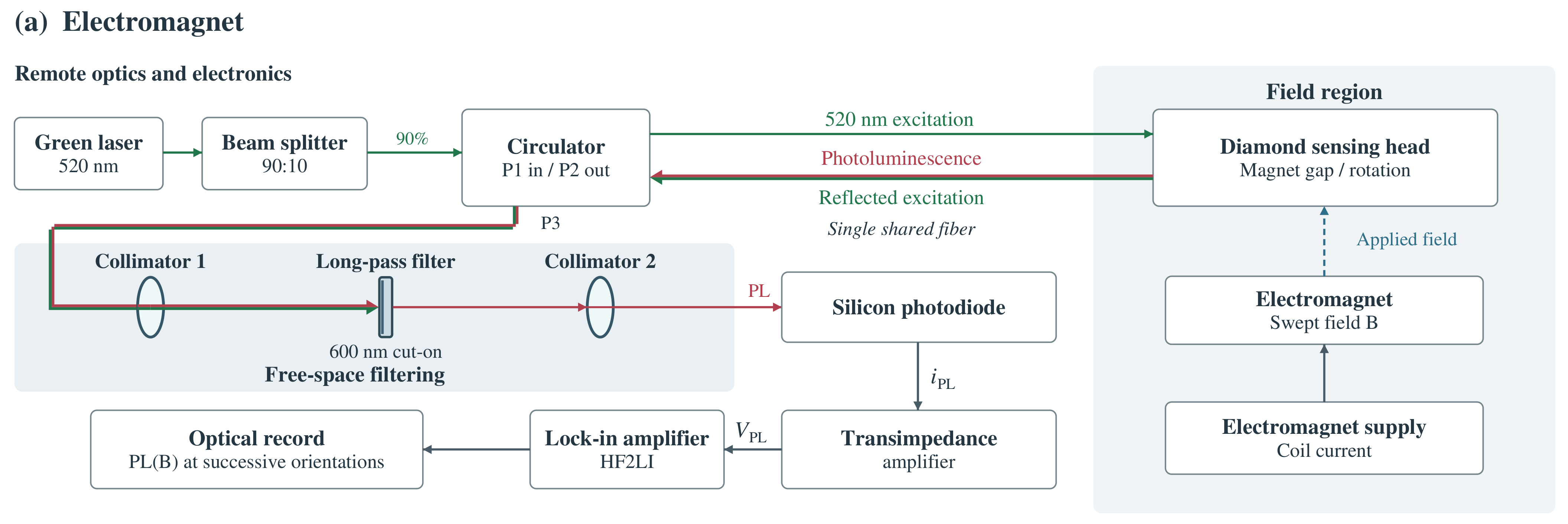}
 \caption{Electromagnet configuration. The optical circulator directs the $520\,\mathrm{nm}$ excitation from port~1 through port~2 to the sensing head. Returning PL and reflected green excitation are routed to port~3. Both reach the first collimator and the long-pass filter; the transmitted PL then passes through the second collimator. The photodiode, TIA and lock-in amplifier convert the collected light into a voltage and acquire its amplitude and phase. Component models are listed in Table~\ref{si-tab:materials}. Green arrows show the laser excitation, red arrows show PL, black arrows show electrical or data paths, and the dashed blue arrow shows magnetic coupling.}
 \label{si-fig:electromagnet}
\end{figure*}

\begin{figure*}[t!]
 \centering
 \includegraphics[width=\textwidth]{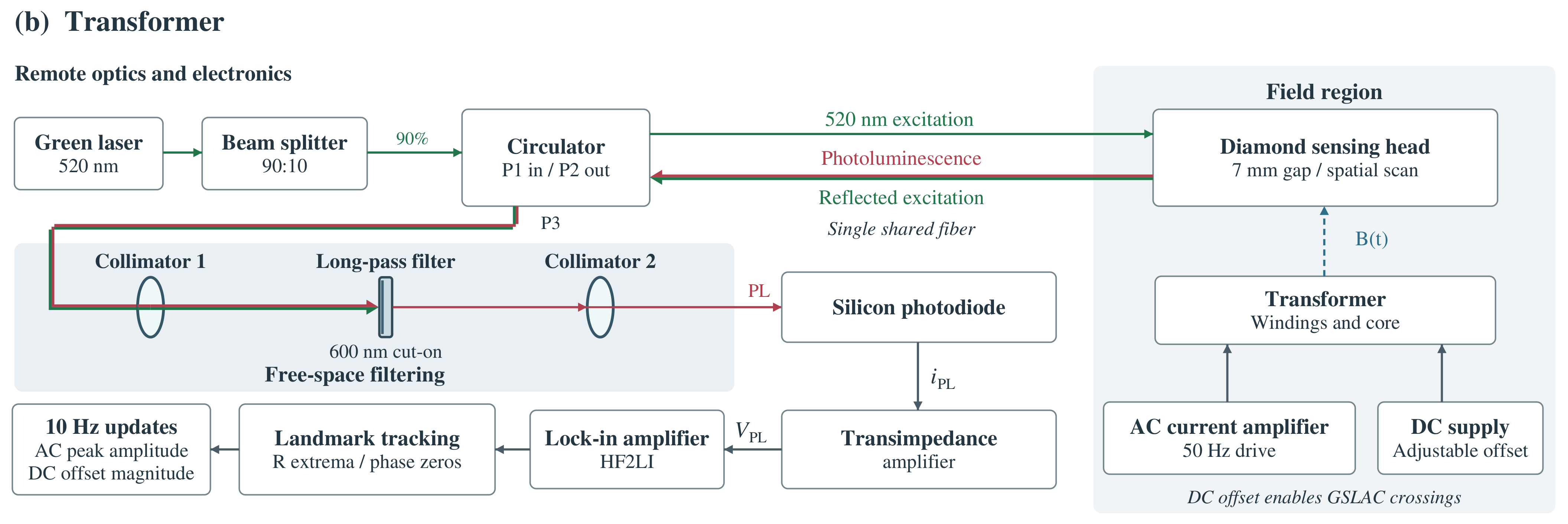}
 \caption{Transformer configuration using the same circulator, collimator--filter--collimator path, photodiode, TIA and lock-in amplifier as Fig.~\ref{si-fig:electromagnet}. The AC excitation generates the alternating field, and the DC contribution shifts the field range to access the GSLAC. The sensing head lies in the approximately $7\,\mathrm{mm}$ split-core gap. As in the electromagnet diagram, reflected green excitation returns with the PL and is rejected at the long-pass filter.}
 \label{si-fig:transformer}
\end{figure*}

The electromagnet and the transformer use the same fiber-coupled optical probe and remote readout (Figs.~\ref{si-fig:electromagnet} and~\ref{si-fig:transformer}). A millimetre-scale Element Six DNV-B1 diamond with a reported NV concentration of $300\,\mathrm{ppb}$ is bonded to the ceramic fiber ferrule with NOA65 optical adhesive. Accounting for losses along the excitation path, we estimate that about $30\,\mathrm{mW}$ of laser power reaches the diamond.

\subsection{Acquisition windows and field conventions}
Each field estimate is obtained from a $100\,\mathrm{ms}$ record of the lock-in amplitude and phase, containing five cycles of the approximately $50\,\mathrm{Hz}$ excitation. Within each record, the algorithm detects amplitude extrema or residual-phase zero crossings, assigns them to magnetic landmarks, and determines an AC amplitude and DC offset compatible with their times. Repeating this procedure produces one AC and one DC estimate per method at $10\,\mathrm{Hz}$. This rate refers to reconstructed field estimates, not to the acquisition rate of the underlying amplitude and phase signals.

The AC field in main Fig.~2 is the peak amplitude of the fitted $50\,\mathrm{Hz}$ sinusoid. For comparison, the Hall AC reading is converted to a sinusoidal-equivalent peak by multiplying its rms indication by $\sqrt{2}$. The DC field is reported as the magnitude of the cycle mean.

\begin{table*}[h!]
\caption{Components of the optical excitation, collection and electrical readout. The free-space long-pass filter is placed between the two collection collimators.}
\label{si-tab:materials}
\centering
\renewcommand{\arraystretch}{1.0}
\begin{ruledtabular}
\begin{tabular}{p{0.16\textwidth}p{0.34\textwidth}p{0.42\textwidth}}
\textbf{Component} & \textbf{Implementation} & \textbf{Function}\\
Diamond & DNVB1, Element Six & Magnetic-field-dependent PL at the fiber-coupled head.\\
Excitation & MDL-NS-520/100mW, CNI; $520\,\mathrm{nm}$ & Optical excitation of the NV ensemble.\\
Optical circulator & WMC4H1F, Thorlabs & Excitation from port~1 to port~2; return collection from port~2 to port~3.\\
Collimators & Two F950FC-B fiber collimators, Thorlabs & Free-space launch and recoupling around the optical filter.\\
Long-pass filter & FELH0600, Thorlabs & Suppression of residual green excitation in the collection path.\\
Photodiode & SM05PD1B, Thorlabs & Conversion of collected PL into photocurrent.\\
TIA & HF2TA, Zurich Instruments & Conversion and amplification of photocurrent into voltage.\\
Lock-in amplifier & HF2LI, Zurich Instruments & Quadrature demodulation and acquisition of $X$, $Y$, $R$ and phase.\\
\end{tabular}
\end{ruledtabular}
\end{table*}

The nominal laser power is $100\,\mathrm{mW}$. The 90:10 splitter sends 90\% of the excitation toward the probe. The green arrow towards the diamond shows the excitation. The two halves of the return arrow show photoluminescence (red) and reflected excitation (green) travelling together via the circulator and collimator~1. In the shaded free-space stage, the long-pass filter blocks the reflected excitation. Only PL reaches collimator~2 and the photodiode. The photodiode produces the PL photocurrent $i_{\mathrm{PL}}$, which the transimpedance amplifier converts to the voltage $V_{\mathrm{PL}}$ supplied to the lock-in.

\subsection{Electromagnet characterization}
This configuration identifies the optical features in PL$(B)$ and examines their dependence on field orientation. The sensing head is placed inside the electromagnet gap, the field is swept, and the diamond is rotated relative to the field. Figure~\ref{si-fig:electromagnet} shows the corresponding block diagram. Figure~1(b) of the main text shows the measured PL up to approximately $130\,\mathrm{mT}$. The full acquisition range varied between sweeps. Fine control of the angle between the field and the NV axes was not available, so the curves are ordered by relative alignment rather than assigned numerical experimental angles.

{The level structure in Sec.~\ref{si-sec:theory} supplies the nominal field scales, while the orientation-dependent numerical fluorescence predicts how the features change during rotation. We compare the measured curves with those predictions to validate the assignment of the ESLAC and GSLAC and the interpretation of their changing visibility. The angles shown in main Fig.~1(b) were estimated by fitting the ensemble PL as described in Sec.~\ref{si-sec:numerics}.}

For a positive field along the selected NV axis, the electronic $m_s=0$ and $m_s=-1$ branches approach near $B=D/\gamma_e$. Reversing the field interchanges the relevant Zeeman branches. A transverse component mixes the states, and spin-selective intersystem crossing modifies the fluorescence~\cite{si-tetienne2012,si-robledo2011}. The three other NV orientations see the field at different angles and contribute to the broad background. Section~\ref{si-sec:theory} gives the electronic and nuclear-spin Hamiltonians and the four local frames used in the model.

For the experimental trace closest to alignment in main Fig.~1(b), local quadratic fits to the two fluorescence minima gave $B_{\mathrm{ESLAC}}=51.8\,\mathrm{mT}$ and $B_{\mathrm{GSLAC}}=103.8\,\mathrm{mT}$. The timing reconstruction uses the original ESLAC reference of $50.7\,\mathrm{mT}$. The seven-level model, summed over the four crystallographic NV orientations, predicts both dips and provides the alignment angles shown in the figure.

The electromagnet supplies the static field for measurements of $\mathrm{PL}(B)$ at different probe orientations. In the transformer experiment the sensing head is placed in the $7\,\mathrm{mm}$ air gap. The winding on the arm being measured produces the $50\,\mathrm{Hz}$ field. A separately controlled current in the winding on the adjacent arm adds a DC offset, shifting the field range reached during each cycle.

Landmark tracking yields the local peak AC field and DC offset magnitude at a $10\,\mathrm{Hz}$ update rate.

\subsection{Relation between amplitude extrema and phase crossings}
The connection between the two observables follows from mixing and filtering inside the lock-in amplifier. Let $V(t)>0$ be the real voltage supplied by the TIA, including its baseline. With reference angular frequency $\omega_r$ and a fixed positive gain $C$, the lock-in mixer first produces
\begin{equation}
 V_{\mathrm{mix}}(t)=C V(t)e^{-i\omega_rt}.
 \label{si-eq:mixer}
\end{equation}
The causal impulse response $h(u)$ of the lock-in low-pass filter then gives
\begin{align}
 Z(t)&=\int_0^{\infty}h(u)V_{\mathrm{mix}}(t-u)\,du\notag\\
 &=Ce^{-i\omega_rt}\int_0^{\infty}h(u)e^{i\omega_ru}V(t-u)\,du.
 \label{si-eq:filter}
\end{align}
For $n$ identical RC stages of time constant $\tau_f$, the continuous-time approximation is~\cite{si-zurichmanual}
\begin{equation}
 H(s)=\int_0^{\infty}h(u)e^{-su}\,du=(1+s\tau_f)^{-n}.
 \label{si-eq:transfer}
\end{equation}
If the voltage changes slowly over the filter memory, its Taylor expansion is
\begin{equation}
 V(t-u)=V(t)-u\dot V(t)+O(u^2\ddot V).
 \label{si-eq:taylor}
\end{equation}
Writing $H_0=H(-i\omega_r)$ and differentiating the transform explicitly gives
\begin{align}
 H'_0&=-\int_0^{\infty}u h(u)e^{i\omega_ru}\,du,\notag\\
 \int_0^{\infty}h(u)e^{i\omega_ru}V(t-u)\,du
 &\simeq H_0V(t)+H'_0\dot V(t).
 \label{si-eq:filter_expansion}
\end{align}
Consequently,
\begin{align}
 Z(t)&\simeq Ce^{-i\omega_rt}H_0V(t)[1+\epsilon(t)],\notag\\
 \epsilon(t)&=\frac{H'_0}{H_0}\frac{\dot V(t)}{V(t)}.
 \label{si-eq:envelope}
\end{align}
For $|\epsilon|\ll1$, $\arg(1+\epsilon)=\operatorname{Im}\log(1+\epsilon)\simeq\operatorname{Im}\epsilon$. Since $C$ and $V$ are positive, the unwrapped phase is therefore
\begin{equation}
 \phi(t)\simeq-\omega_rt+\phi_0+
 \operatorname{Im}\!\left(\frac{H'_0}{H_0}\right)\frac{\dot V(t)}{V(t)},
 \label{si-eq:phase_unwrapped}
\end{equation}
where $\phi_0=\arg(H_0)$ includes a constant instrument phase offset. Removing the reference rotation and that offset defines
\begin{equation}
 \theta_{\mathrm{res}}(t)\equiv\phi(t)+\omega_rt-\phi_0
 \simeq k\frac{\dot V(t)}{V(t)}.
 \label{si-eq:phase}
\end{equation}
The coefficient follows directly from the filter derivative:
\begin{align}
 H'(s)&=-n\tau_f(1+s\tau_f)^{-n-1},\notag\\
 \frac{H'_0}{H_0}&=-\frac{n\tau_f}{1-i\omega_r\tau_f}
 =-\frac{n\tau_f(1+i\omega_r\tau_f)}{1+(\omega_r\tau_f)^2},\notag\\
 k&=-\frac{n\omega_r\tau_f^2}{1+(\omega_r\tau_f)^2}.
 \label{si-eq:k}
\end{align}
The coefficient $k$ has units of seconds when phase is expressed in radians. To leading order, $R\simeq C|H_0|V$ and $\dot R/R\simeq\dot V/V$, because the constant gain cancels. Let $R_s$ be the smoothed amplitude. An effective relative delay $\delta t$ accounts for a temporal displacement between corresponding features in the amplitude and residual-phase channels, for example due to their different processing filters. We define $\delta t>0$ when a phase feature occurs later than its amplitude counterpart. After aligning the two channels,
\begin{equation}
 \theta_{\mathrm{res}}(t+\delta t)\simeq k\frac{\dot R_s(t)}{R_s(t)}.
 \label{si-eq:phaseR}
\end{equation}
At an isolated amplitude extremum $t_*$, $\dot R_s(t_*)=0$, so
\begin{align}
 \theta_{\mathrm{res}}(t_*+\delta t)&\simeq0,\label{si-eq:zero}\\
 \dot\theta_{\mathrm{res}}(t+\delta t)&\simeq k\left[
 \frac{\ddot R_s(t)}{R_s(t)}-\frac{\dot R_s(t)^2}{R_s(t)^2}\right],\notag\\
 \dot\theta_{\mathrm{res}}(t_*+\delta t)&\simeq
 k\frac{\ddot R_s(t_*)}{R_s(t_*)}.\label{si-eq:curvature}
\end{align}
For negative $k$, a maximum has $\ddot R_s<0$ and thus gives an upward phase crossing; a minimum has $\ddot R_s>0$ and gives a downward crossing. A sharper amplitude feature produces a steeper phase crossing. This explains why both observables identify the same events while their timing precision can differ. The relations use the stated mixer convention and the first-order filter approximation; smoothing and finite filter memory can shift the measured event times.

Timing precision depends on the shape of the optical feature. At a phase crossing, a fluctuation $\sigma_\Theta$ moves the apparent crossing time further when the local slope $\dot\Theta$ is small. At an extremum of $R$, the derivative $\dot R$ crosses zero, so its noise and the local curvature $\ddot R$ play the same roles. To first order,
{
\begin{equation}
\sigma_{t,\Theta}\simeq\frac{\sigma_\Theta}{|\dot\Theta|},\qquad \sigma_{t,R}\simeq\frac{\sigma_{\dot R}}{|\ddot R|},\qquad \sigma_{B,j}\simeq|\dot B(t_j)|\,\sigma_{t,j}.
\label{si-eq:timingnoise}
\end{equation}
}
Here $\sigma_{B,j}$ is the field-equivalent uncertainty of one crossing at time $t_j$. The stability of the reconstructed field is measured over many successive records in Secs.~\ref{si-sec:allan} and~\ref{si-sec:asd}.

\subsection{Event assignment and separate estimators}
The reconstruction begins by detecting candidate events from either local extrema of $R$ or zero crossings of the residual phase. These events are then assigned to zero field or to a reachable signed anticrossing branch, taking their order within the cycle into account. This second step is necessary because an optical stationary point is not always an anticrossing. For an instantaneous response $R=F[B(t)]$, the identity $\dot R=F'(B)\dot B$ shows that a turning point of the magnetic field can also produce an extremum of $R$.

Four estimators are considered: amplitude with LAC and $B=0$, phase with LAC and $B=0$, amplitude with LAC only, and phase with LAC only. Here LAC denotes the accessible level-anticrossing landmarks; it does not require both ESLAC and GSLAC to occur in every cycle. The shorter label ``all'' in the dynamic figure means LAC plus zero field. The amplitude and phase outputs are processed separately, even though they originate from the same detector record.

For a sinusoidal field at angular frequency $\omega=2\pi f$, the waveform along the common field axis is
\begin{equation}
B(t)=B_{\mathrm{DC}}+B_{\mathrm{AC,pk}}\sin(\omega t+\phi).
\label{si-eq:waveform}
\end{equation}

Each assigned event supplies the constraint $B(t_j)=b_j$. At a known frequency, Eq.~\eqref{si-eq:waveform} can be expressed in the linear form
\begin{equation}
 b_j=d+u\sin\omega t_j+v\cos\omega t_j,
 \label{si-eq:inverse}
\end{equation}
with $d=B_{\mathrm{DC}}$ and $B_{\mathrm{AC,pk}}=\sqrt{u^2+v^2}$. This form makes the information provided by the events explicit. Zero-field passages constrain the waveform geometry, whereas a known nonzero landmark fixes the absolute field scale. The assigned events must span enough independent phases to determine the parameters; adding events at nearly redundant phases does not necessarily improve the estimate.

In the DC sweep, the field crosses $+B_{\mathrm{ESLAC}}$ as it rises towards the positive crest and again as it falls. A second pair of crossings occurs at $-B_{\mathrm{ESLAC}}$ on either side of the trough. Let $\Delta t_+$ be the time spent above $+B_{\mathrm{ESLAC}}$ and $\Delta t_-$ the time spent below $-B_{\mathrm{ESLAC}}$. A larger AC amplitude lengthens both intervals. A positive DC offset lengthens the first and shortens the second. For a sinusoidal field at frequency $f$, the measured intervals therefore give both the peak amplitude $B_{\mathrm{AC,peak}}$ and the offset $B_{\mathrm{DC}}$ through
\begin{equation}
\begin{aligned}
B_{\mathrm{AC,peak}}\cos(\pi f\Delta t_+)&=B_{\mathrm{ESLAC}}-B_{\mathrm{DC}},\\
B_{\mathrm{AC,peak}}\cos(\pi f\Delta t_-)&=B_{\mathrm{ESLAC}}+B_{\mathrm{DC}}.
\end{aligned}
\label{si-eq:widths}
\end{equation}

The dips are identified from their order within the cycle. Interchanging the two half-cycles changes the sign of the inferred offset, so we report $|B_{\mathrm{DC}}|$. If only one ESLAC branch is reached, that pair of dips gives just one interval. When the field also crosses zero, the spacing of the zero-field peaks fixes the ratio $|B_{\mathrm{DC}}|/B_{\mathrm{AC,peak}}$. Together with the ESLAC interval, this determines both magnitudes.

\begin{figure}[H]
\centering\includegraphics[width=.86\linewidth]{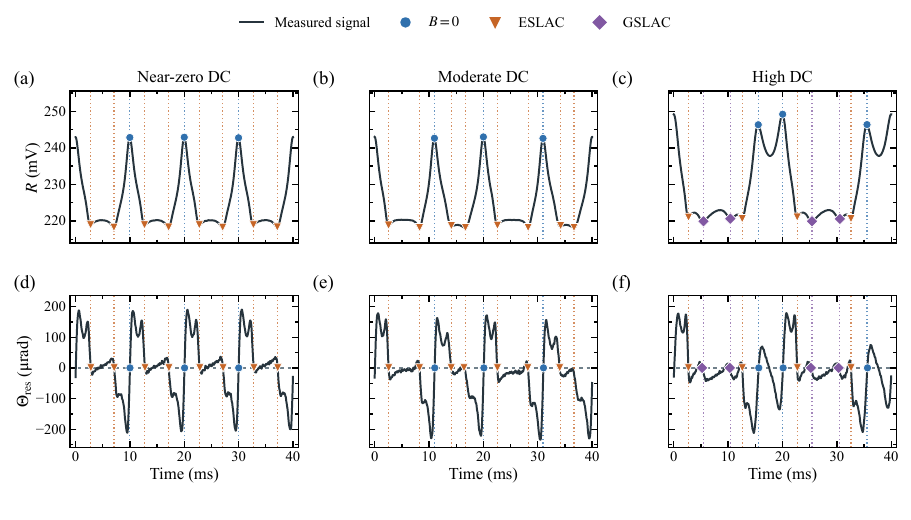}
\caption{Measured temporal records over two field cycles (40 ms) at three DC offsets. Upper panels show the lock-in amplitude and lower panels the residual phase. The vertical guides pair optical landmarks across the two observables. The high-offset record reaches the GSLAC near one crest of the cycle.}
\label{si-fig:cycles}
\end{figure}

Figure~\ref{si-fig:cycles} shows the change in the optical signal as the offset increases. In the high-offset record, the DC winding shifts one crest far enough to reach the GSLAC at $103.8\,\mathrm{mT}$, producing the additional pair of dips marked by purple diamonds. The largest field magnitude reconstructed for the four traces in main Fig.~2(c,e) was $77.9\,\mathrm{mT}$.

\section{Theoretical Background}

\label{si-sec:theory}

\subsection{The NV Center}\label{si-sec:nv_center}

\begin{figure}
    \centering
    \includegraphics[width=1\linewidth]{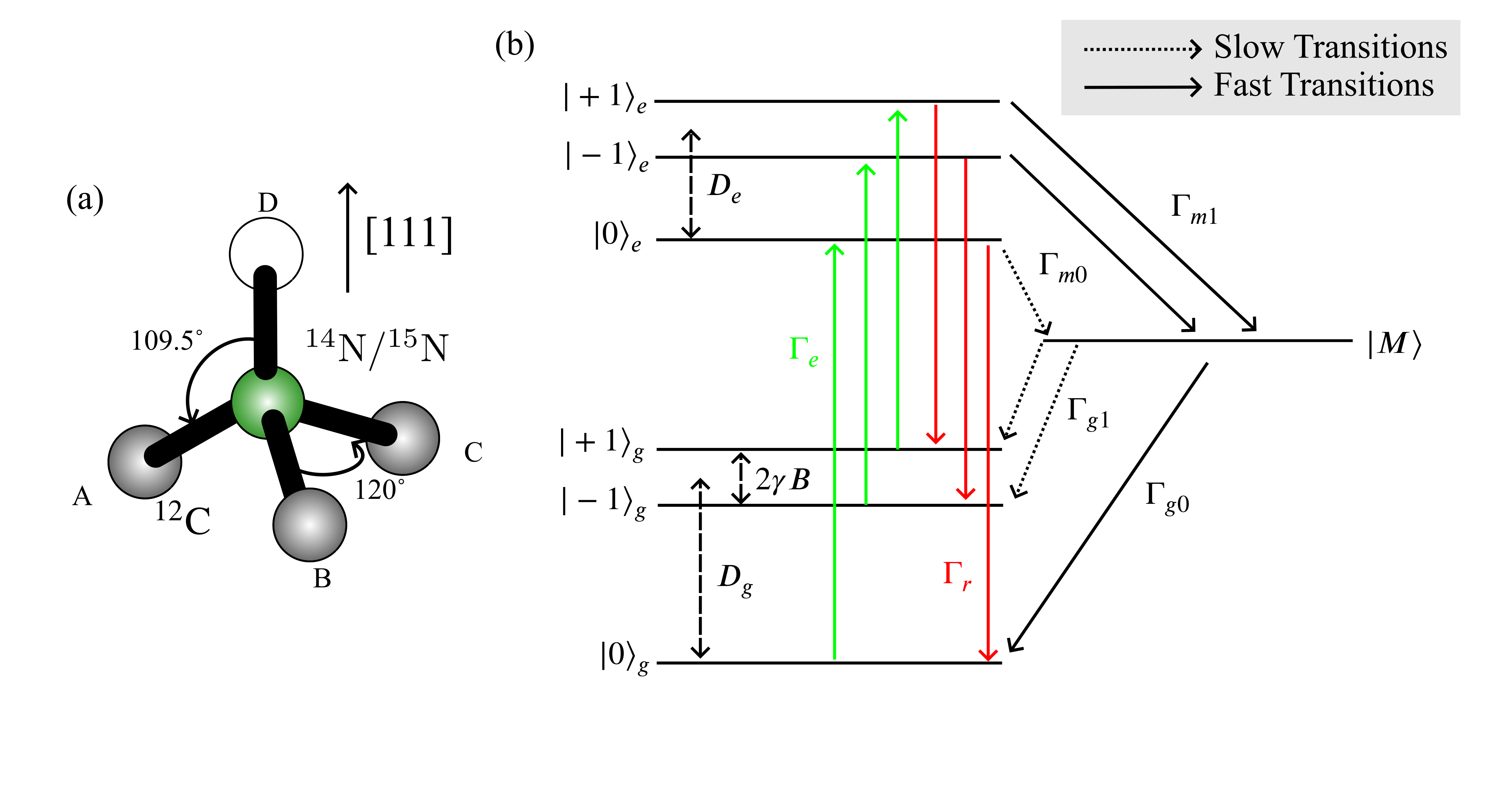}
    \caption{A schematic and state structure of the NV center in diamond. (a) shows a pictorial diagram of a nitrogen atom (green) with the four possible positions of the vacancy to define the NV axis in the diamond lattice, where the [111] axis is labeled as D. (b) illustrates a seven-state model of the electronic system of the NV center, with a ground-state spin-1 manifold, an excited-state spin-1 manifold and a metastable singlet state. Dashed lines represent the energy level splitting of the spin-1 systems due to the zero-field-splitting ($D_{g,e}$) and Zeeman splitting ($2\gamma B$) due to an applied magnetic field. Solid and dotted lines indicate non-unitary processes with rate $\Gamma_k$ of laser pumping to the excited-state, radiative decay to the ground-state and intersystem crossing decay through the metastable state. Dotted lines represent slower decay channels. All rates used in simulations can be found in Tab. \ref{si-tab: rates}}
    \label{si-fig:nv_structure}
\end{figure}

To model the photodynamics of the NV center in a magnetic field, we approximate the electronic system with a seven-state model \cite{si-tetienne2012,si-staacke2020}. Spin-selective optical readout and measured optical dynamics motivate its dissipative transitions \cite{si-steiner2010,si-robledo2011}, while models resolving the host nuclear spin extend this description \cite{si-poggiali2017}. The model comprises ground state and excited state spin-1 manifolds and a seventh, metastable state that mediates intersystem crossing. The zero-field splittings (ZFS) of the ground and excited manifolds are denoted by $D_g$ and $D_e$, respectively, and the local $z$ axis follows the NV symmetry axis. We write the external magnetic field as $\mathbf{B}=B(\cos\beta\sin\alpha\mathbf{e}_x+\sin\beta\sin\alpha\mathbf{e}_y+\cos\alpha\mathbf{e}_z)$, where $\alpha$ is the polar angle from the [111] axis in Fig. \ref{si-fig:nv_structure} and $\beta$ is the azimuthal angle. Neglecting the host nitrogen nuclear spin and taking the same electron gyromagnetic ratio for both manifolds, the Hamiltonian in frequency units is
\begin{equation}
\hat H_{g,e}=D_{g,e}(\hat{S}_z^{g,e})^2+\gamma\mathbf{B}\cdot\hat{\mathbf{S}}^{g,e}
\label{si-eq:nv_hamiltonian}
\end{equation}
with $\gamma = 28.025\,\mathrm{GHz/T}$, $D_g=2.87\,\mathrm{GHz}$ and $D_e=1.42\,\mathrm{GHz}$ and $\hat{\mathbf{S}}^{g,e}$ are the spin-1 operators of each manifold $g,e$ with basis states $\{|1\rangle_{g,e},|0\rangle_{g,e},|-1\rangle_{g,e}\}$. Initially, the NV center is assumed to occupy the ground-state manifold with a thermal distribution of its spin states. Optical excitation transfers population to the excited-state manifold. The system can then return to the ground-state manifold through a spin-conserving radiative transition or decay nonradiatively through the metastable state, producing spin-selective optical pumping \cite{si-robledo2011}. These transitions are represented by jump operators in a Lindblad master equation.

\subsection{Alignment dependence of LAC}

\begin{figure}
    \centering
    \includegraphics[width=0.8\linewidth]{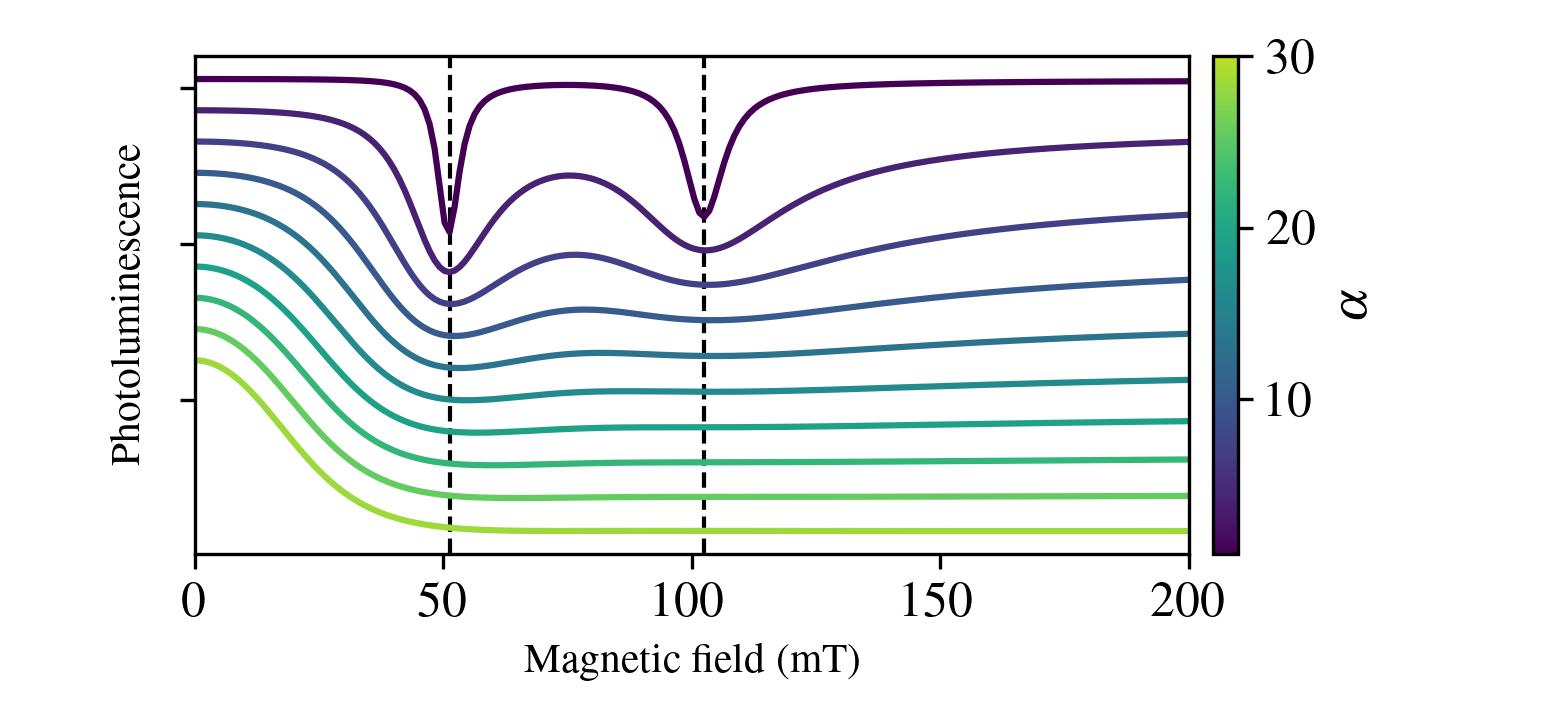}
    \caption{Simulations of single orientation NV photoluminescence (PL) with magnetic field for a range of alignment angles $\alpha$. For smaller angles the ESLAC and GSLAC are seen as clear dips at the expected positions (dashed lines). As the angle increases, the dips broaden, but the expected field value only shifts to second order in $\alpha$. For $\alpha  > 8^\circ$, the LAC dips are no longer visible and only a broad decrease in PL is seen.}
    \label{si-fig: ang-dep}
\end{figure}

In general, the eigenvalues and eigenvectors for the Hamiltonian of a three level system can be solved analytically. However, their full expression may be hard to interpret. To simplify the problem, we make the assumption that the angle of ``misalignment'' from the quantization axis, $\alpha$, is small, or in general that $\gamma B_x \ll D_g$ where $B_x = B\sin\alpha$. Then, the off-diagonal terms are small perturbations and, for the most part, do not participate in the dynamics. However, there is a special condition in which the off-diagonal terms should not be neglected. At this condition, the states $|-1\rangle_g$ and $|0\rangle_g$ have degenerate unperturbed eigenvalues. In this regime, we can neglect $|1\rangle_g$ as it decouples from the remaining two states $\{|-1\rangle_g,|0\rangle_g\}$, which form a psuedospin subspace. Here, the Hamiltonian can be written
\begin{align}
\hat{\tilde{H}}_g &= \frac{\left(D_g - \gamma B \cos\alpha\right)}{2}\mathbb{I} + \frac{1}{2}\begin{matrix}
|-1\rangle_g\\
|0\rangle_g
\end{matrix}
\begin{pmatrix}
D_g - \gamma B\cos\alpha & \sqrt{2}\gamma B \sin\alpha \\
\sqrt{2} \gamma B \sin\alpha & - D_g + \gamma B \cos\alpha
\end{pmatrix} \nonumber\\
&= \frac{\left(D_g - \gamma B \cos\alpha\right)}{2}\mathbb{I} + \frac{1}{2}\mathbf{h}\cdot\hat{\boldsymbol{\sigma}},
\end{align}
where $\mathbf{h} = \omega_g (\sin\theta_g,0,\cos\theta_g)$ defining $\tan\theta_g = \sqrt{2}\gamma B \sin\alpha / (D_g - \gamma B \cos\alpha)$ and \begin{equation}
\omega_g = \sqrt{(D_g - \gamma B \cos\alpha)^2 + 2 \gamma^2 B^2 \sin^2\alpha}.
\label{si-Eq: magEffect}
\end{equation} The solutions to this $2\times 2$ Hamiltonian can be found with ease as
\begin{align}
|\chi_+\rangle_g &= \cos\left(\frac{\theta_g}{2}\right)|-1\rangle_g + \sin\left(\frac{\theta_g}{2}\right)|0\rangle_g,\quad \epsilon_+ = \frac{\omega_g}{2}\\
|\chi_-\rangle_g &= -\sin\left(\frac{\theta_g}{2}\right)|-1\rangle_g + \cos\left(\frac{\theta_g}{2}\right)|0\rangle_g,\quad \epsilon_- = - \frac{\omega_g}{2}.
\end{align}
We want to find the level anti-crossing (LAC) when varying the strength of the magnetic field in the eigenspectrum which will correspond to a region in which maximum spin mixing occurs. This is the turning point of the eigenvalues detailed in Eq.\eqref{si-Eq: magEffect}. We can find this by realizing that the eigenvalues are hyperbolas with respect to $B$, although the expression in Eq.\eqref{si-Eq: magEffect} is not written in standard form. We can re-arrange into the standard form by completing the square, such that
\begin{equation}
\omega_g(B) = \sqrt{(2 - \cos^2\alpha)\left(\gamma B - \frac{D_g \cos\alpha}{2 - \cos^2\alpha}\right)^2 + \frac{2D_g^2\sin^2\alpha}{2 - \cos^2\alpha}},
\end{equation} or of the form $y = \sqrt{b(x - a)^2 + c^2}$. For a hyperbola, the turning point is found when the bracket in the square-root is zero, or when $x = a$. Under this condition, in our case we find that the maximal mixing occurs when 
\begin{equation}
B_\mathrm{GSLAC} = \frac{D_g}{\gamma}\frac{\cos\alpha}{2 - \cos^2\alpha} \approx \frac{D_g}{\gamma}\left(1 - \frac{3\alpha^2}{2}\right)
\label{si-Eq: GSLAC}
\end{equation} where the approximate form is under the small angle approximation $\alpha \ll 1$. There are two things to note here: first, that for small $\alpha$ we recover the expected mixing condition $B_{\mathrm{GSLAC}} = D_g / \gamma$ also known as the ground-state LAC (GSLAC); second, when $\alpha = 0$, no spin mixing occurs, since $\sin\alpha = 0$ and the Zeeman states remain eigenstates. As the excited state has a similar spin state structure, the same arguments can be applied leading to an excited-state LAC (ESLAC), with $B_{\mathrm{ESLAC}} = D_e / \gamma$.

\begin{figure}
    \centering
    \includegraphics[width=0.8\linewidth]{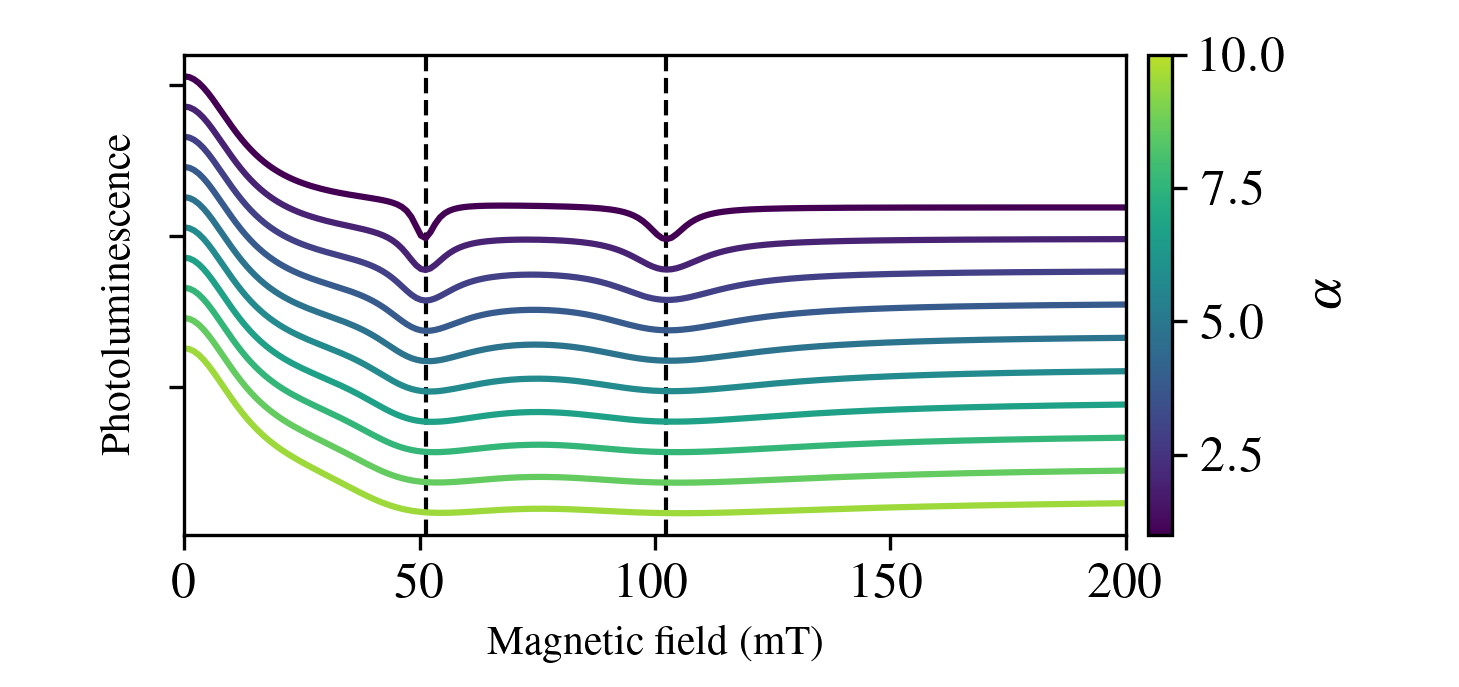}
    \caption{Simulations of NV photoluminescence (PL) with magnetic field including all 4 NV orientations for a range of different alignment angles $\alpha$ from the [111] NV orientation. As with Fig. \ref{si-fig: ang-dep}, the ESLAC and GSLAC are seen in the response of the nearly aligned orientation. These dips are lost for $\alpha > 8^\circ$. In contrast to the single orientation simulations, there is a broad decrease in PL for larger fields, due to the contribution from the remaining three misaligned orientations. }
    \label{si-fig: ang-dep_all}
\end{figure}

\subsection{Different Orientations}\label{si-sec:nv_orientations}

The fluorescence of an NV ensemble includes contributions from all four crystallographic orientations, each with a different alignment relative to the applied field. We calculate each contribution in the corresponding local frame by rotating the magnetic-field coordinates using
\begin{equation}
R_{\mathrm{rot}}(\theta,\varphi)=R_z(\varphi)R_y^{T}(\theta)R_z^{T}(\varphi),
\label{si-eq:nv_rotation}
\end{equation}
where the rotation matrices in Cartesian coordinates are
\begin{equation}
R_z(\varphi)=\begin{pmatrix}
\cos\varphi&-\sin\varphi&0\\
\sin\varphi&\cos\varphi&0\\
0&0&1
\end{pmatrix}
\label{si-eq:nv_rz}
\end{equation}
\begin{equation}
R_y(\theta)=\begin{pmatrix}
\cos\theta&0&\sin\theta\\
0&1&0\\
-\sin\theta&0&\cos\theta
\end{pmatrix}
\label{si-eq:nv_ry}
\end{equation}
The Hamiltonian for each rotated NV orientation is then
\begin{equation}
\hat H_{g,e}=D_{g,e}({\hat{S}_z^{g,e}})^2+\gamma\mathbf{B}'\cdot\hat{\mathbf{S}}^{g,e}
\label{si-eq:nv_oriented_hamiltonian}
\end{equation}
where $\mathbf{B}'=R_{\mathrm{rot}}\mathbf{B}$ is the field expressed in the local NV frame. The rotation angles for the four axes are listed in Table~\ref{si-tab:nv_orientations}. Figure \ref{si-fig: ang-dep_all} shows the calculated ensemble fluorescence contrast as a function of $B$ and $\alpha$, including all four orientations. Misaligned orientations contribute to the broad decrease in fluorescence at high fields, while the ESLAC and GSLAC remain visible near alignment with the [111] axis.

\begin{table}[!h]
\caption{NV orientations and rotation angles defining their local reference frames. Labels are related to orientations illustrated in Fig. \ref{si-fig:nv_structure}.}
\label{si-tab:nv_orientations}
\centering
\begin{tabular}{c|c|c}
Axis & $\theta$ (deg) & $\varphi$ (deg)\\\hline
D & 0 & 0\\
C & 109.5 & 240\\
B & 109.5 & 120\\
A & 109.5 & 0
\end{tabular}
\end{table}

\begin{figure}[!t]
\centering
\includegraphics[width=\columnwidth]{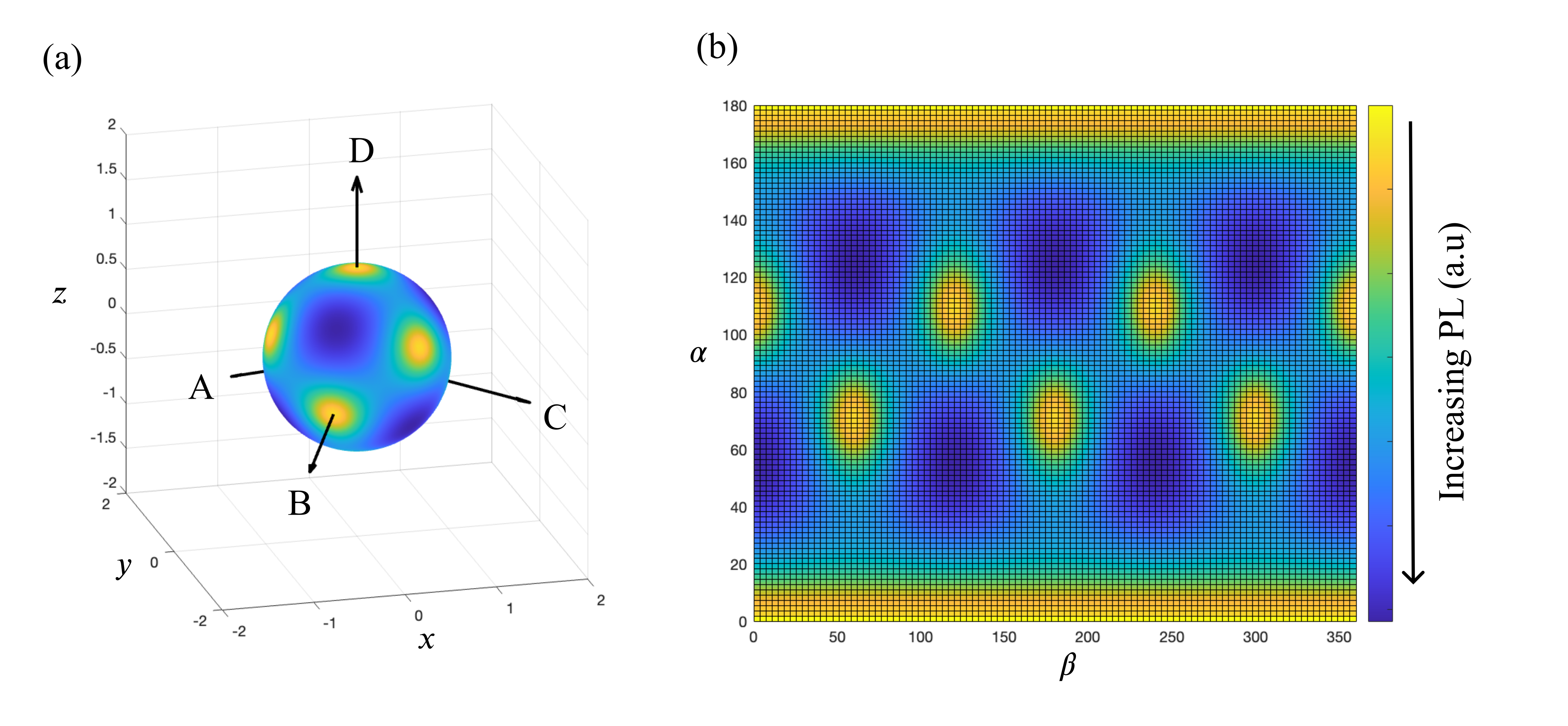}
\caption{Illustration of angular fluorescence response of an NV ensemble near the GSLAC, shown relative to the response for alignment along [111]. (a) Response displayed on a sphere; arrows indicate the NV orientations. Yellow areas indicate when the magnetic field is aligned (or anti-aligned) with one of the 4 NV orientations and there is a loss in photoluminescence. (b) Equirectangular projection, with $\beta$ and $\alpha$ on the horizontal and vertical axes, respectively.}
\label{si-fig:orientations}
\end{figure}

Figure \ref{si-fig:orientations} extends the calculation to all field directions at a fixed magnitude $B \simeq B_\mathrm{GSLAC}$. Panel (a) displays the fluorescence response on a sphere, with surface positions corresponding to field directions $(\alpha,\beta)$. The strongest angular changes occur near alignment or anti-alignment with the NV axes. Panel (b) shows an equirectangular projection of the same response.

\subsection{Nitrogen Host}

In the previous sections, we have neglected the influence of the nitrogen host of the NV center. The nitrogen nuclei can be either the $^{14}$N or $^{15}$N isotope, however the natural abundance of $^{14}$N is 99.6\%, so only this isotope is considered in our simulations. The $^{14}$N  isotope is a spin-1 system which we represent with operators $\hat{I}$. As with the NV, it has a Zeeman and a quadrupole term in the Hamiltonian, but due to the close proximity there is a hyperfine coupling to the NV electronic system which induces a hyperfine splitting. Thus, the full Hamiltonian including the nitrogen host is written
\begin{equation}
\hat{H}_{g,e} = \gamma \mathbf{B}\cdot \hat{\mathbf{S}}^{g,e} + \gamma_n \mathbf{B}\cdot \hat{\mathbf{I}} + D_{g,e} ({\hat{S}_z^{g,e}})^2 +  Q \hat{I}^2_z + \hat{\mathbf{I}} \cdot \mathbb{A}_{g,e} \cdot \hat{\mathbf{S}}^{g,e}
\end{equation} where $\gamma_n = -3.08\,\mathrm{MHz} / \mathrm{T}$ is the nitrogen gyromagnetic ratio, $Q = -4.95 \,\mathrm{MHz}$ is the quadrupole strength and $\mathbb{A}_{g,e}$ is the hyperfine tensor for the hyperfine interaction $\hat{H}_\mathrm{hf}$ in the ground-state and excited-state manifolds. The hyperfine tensor has been found to vary between the two manifolds \cite{si-steiner2010,si-poggiali2017}. Due to the symmetry of the NV center, this interaction is axially symmetric, and the hyperfine tensor is diagonal in the NV frame \cite{si-felton2009}. Taking the ground state as an example, the hyperfine interaction Hamiltonian can be written as
\begin{equation}
\hat{H}_{\mathrm{hf},g} = A_{g,z} \hat{I}_z\hat{S}_z^g + A_{g,\perp} (\hat{I}_x \hat{S}_x^g + \hat{I}_y \hat{S}_y^g)
\end{equation}
where $A_{g,z} = -2.162\,\mathrm{MHz}$, $A_{g,\perp} = -2.62\,\mathrm{MHz}$. The excited state has a similar form but with couplings $A_{e,z} = -40\,\mathrm{MHz}$ and $A_{e,\perp} = -23\,\mathrm{MHz}$. With the nitrogen added to each NV state manifold, there are now a total of 21 states in this system.

\subsection{Numerical Simulations}\label{si-sec:numerics}

\begin{table}[!h]
    \centering
    \begin{tabular}{c|c|c}
        Rate & Transition & Value (MHz)\\\hline
        $\Gamma_e$ & $|m_s\rangle_g \to |m_s\rangle_e$ & $\sim$ 2\\
        $\Gamma_r$ & $|m_s\rangle_e \to |m_s\rangle_g$ & 60\\
        $\Gamma_{m0}$ & $|0\rangle_e \to |M\rangle$ & 3.85\\
        $\Gamma_{m1}$ & $|\pm1\rangle_e \to |M\rangle$ & 50\\
        $\Gamma_{g0}$ & $|M\rangle \to |0\rangle_g$ & 5\\
        $\Gamma_{g1}$ & $|M\rangle \to |\pm1\rangle_g$ & 1.25\\
    \end{tabular}
    \caption{Transition rates of the seven-state model in Fig.~\ref{si-fig:nv_structure}(b). Each row defines a jump operator $\hat{A}_k = |j\rangle\langle i|$ for the transition $i\to j$, with $m_s\in\{0,\pm1\}$ and $|M\rangle$ the metastable state. PL is the emission rate at $2\,\mu\mathrm{s}$ [Eq.~\eqref{si-eq:PL}].}
    \label{si-tab: rates}
\end{table}

The PL simulations shown in Figs. \ref{si-fig: ang-dep_all}, \ref{si-fig: ang-dep} and \ref{si-fig:orientations} combine the coherent dynamics within each manifold, described by the Hamiltonians above, with the incoherent processes of the optical cycle indicated in Fig.~\ref{si-fig:nv_structure}(b): laser pumping from the ground to the excited manifold, spin-conserving radiative decay, and non-radiative intersystem crossing through the metastable state. We treat these within a Lindblad equation framework.

For a closed system, the density matrix evolves under the von Neumann equation
\begin{equation}
\dot{\rho}(t) = -2\pi i[\hat{H},\rho(t)] \equiv \mathcal{L}_H\rho(t),
\end{equation}
where $\mathcal{L}_H = -2\pi i[\hat{H},\,\bullet\,]$ is the corresponding superoperator. For the seven-state model, the Hamiltonian is block diagonal over the ground-state triplet, excited-state triplet and metastable singlet, $\hat{H} = \hat{H}_g \oplus \hat{H}_e \oplus \hat{H}_m$, with $\hat{H}_{g,e}$ given by Eq.~\eqref{si-eq:nv_hamiltonian} and $\hat{H}_m = 0$. Incoherent transitions are included through a dissipator $\mathcal{D}$, giving the Lindblad equation
\begin{equation}
\dot{\rho}(t) = -2\pi i[\hat{H},\rho(t)] + \mathcal{D}[\rho(t)] \equiv \mathcal{L}\rho(t),
\label{si-Eq: lindEq}
\end{equation}
with
\begin{equation}
\mathcal{D}[\rho] = \sum_{k}\Gamma_{k}\left(\hat{A}_k \rho \hat{A}_k^\dagger - \frac{1}{2}\{\hat{A}_k^\dagger \hat{A}_k,\rho\}\right).
\end{equation}
Each index $k$ labels a transition $i \to j$ between two levels in Fig.~\ref{si-fig:nv_structure}(b), with jump operator $\hat{A}_k = |j\rangle\langle i|$ and rate $\Gamma_k$. Laser pumping is modeled as an incoherent, spin-conserving transition $|m_s\rangle_g \to |m_s\rangle_e$ at a rate proportional to the laser intensity. The jump operators and rates are listed in Table~\ref{si-tab: rates}.

When the $^{14}$N host is included, each electronic level is extended by the nuclear spin, giving the 21-state model described above. The Hamiltonians $\hat{H}_{g,e}$ then include the nuclear Zeeman, quadrupole and hyperfine terms, and $\hat{H}_m = Q\hat{I}_z^2 + \gamma_n\mathbf{B}\cdot\hat{\mathbf{I}}$, because the singlet has no electronic spin and hence no hyperfine coupling. The optical transitions are assumed to conserve the nuclear spin, so each jump operator becomes $\hat{A}_k\otimes\mathbb{I}_N$.

Equation~\eqref{si-Eq: lindEq} can be integrated numerically for arbitrary time-dependent $\mathcal{L}$. For the constant-power illumination considered here, $\mathcal{L}$ is time independent, and the solution is
\begin{equation}
\rho(t) = \mathcal{V}(t)\,\rho(0), \qquad \mathcal{V}(t) = e^{\mathcal{L}t},
\end{equation}
which is evaluated by exponentiating the matrix representation of $\mathcal{L}$ in Liouville space ($49\times49$ for the seven-state model and $441\times441$ with the $^{14}$N included).

At room temperature $k_B T \gg D_g$, so we take the initial state to be maximally mixed within the ground-state manifold, $\rho(0) = (\mathbb{I}_3 \oplus 0_3 \oplus 0_1)/3$, or $(\mathbb{I}_9 \oplus 0_9 \oplus 0_3)/9$ with the nitrogen spin included. The system then evolves under continuous laser pumping. The instantaneous photon emission rate is $R(t) = \mathrm{Tr}[\hat{R}\rho(t)]$, where
\begin{equation}
\hat{R} = \Gamma_r \sum_{m_s = 0,\pm 1} |m_s\rangle_e\,{}_e\langle m_s|
\end{equation}
is the radiative decay rate $\Gamma_r$ times the projector onto the excited-state manifold. Under continuous illumination, we take the photoluminescence (PL) to be the emission rate after an evolution time $t_l = 2\,\mu\mathrm{s}$,
\begin{equation}
\mathrm{PL}(B,\alpha) = \mathrm{Tr}[\hat{R}\rho(t_l)] .
\label{si-eq:PL}
\end{equation}
For the ensemble (Figs.~\ref{si-fig: ang-dep_all} and \ref{si-fig:orientations}), Eq.~\eqref{si-Eq: lindEq} is solved separately for each orientation using the local-frame Hamiltonian of Eq.~\eqref{si-eq:nv_oriented_hamiltonian}. The total PL is the sum of the four contributions, $\mathrm{PL} = \sum_{i\in\{A,B,C,D\}} \mathrm{PL}_i$, assuming equal populations of the four orientations. In Fig.~\ref{si-fig:orientations}, the contrast is taken relative to the PL for a field aligned along [111] instead of zero field.

To compare with experiment, we fit the simulated ensemble PL to four measured field sweeps from the electromagnet, three spanning $0$-$150\,\mathrm{mT}$. Since the absolute PL depends on collection efficiency and background, simulation and data are related by $\mathrm{PL}^{\mathrm{exp}}_k \approx a_k\,\mathrm{PL}^{\mathrm{sim}}_k + b_k$ for each dataset $k$. For any trial set of model parameters, $a_k$ and $b_k$ are obtained by linear least squares inside the residual (variable projection), so the nonlinear optimization runs only over the physical parameters: a misalignment angle $\alpha_k$ for each dataset, the pump rate $\Gamma_p$, and a shared zero-field splitting $D_e$ and $D_g$. Freeing $D_e$ accounts for axial strain and temperature shifts of the excited state. For optimization, the chosen cost function was the residual between the simulation and the experimental sweep. The final optimized fits are presented in the Fig. 1(b) in the main paper.

\section{Stability versus averaging time}\label{si-sec:allan}
The Allan deviation shows how the stability of the field measurement changes with averaging time $\tau$. It compares the mean AC amplitude, or DC offset magnitude, in two successive intervals of duration $\tau$. The overlapping calculation repeats this comparison starting at every available sample.

For $N$ field measurements sampled at $t_j$ with spacing $\Delta t=0.1\,\mathrm{s}$, each average $\bar B(t_j;\tau)$ contains $m=\tau/\Delta t$ samples starting at $t_j$. The overlapping Allan variance is~\cite{si-riley2008}
{
\begin{equation}
\sigma_B^2(\tau)=\frac{1}{2(N-2m+1)}\sum_{j=1}^{N-2m+1}\left[\bar B(t_j+\tau;\tau)-\bar B(t_j;\tau)\right]^2,\qquad m=\tau/\Delta t.
\label{si-eq:allan}
\end{equation}
}

\begin{figure}[htbp]
\centering\includegraphics[width=.94\linewidth]{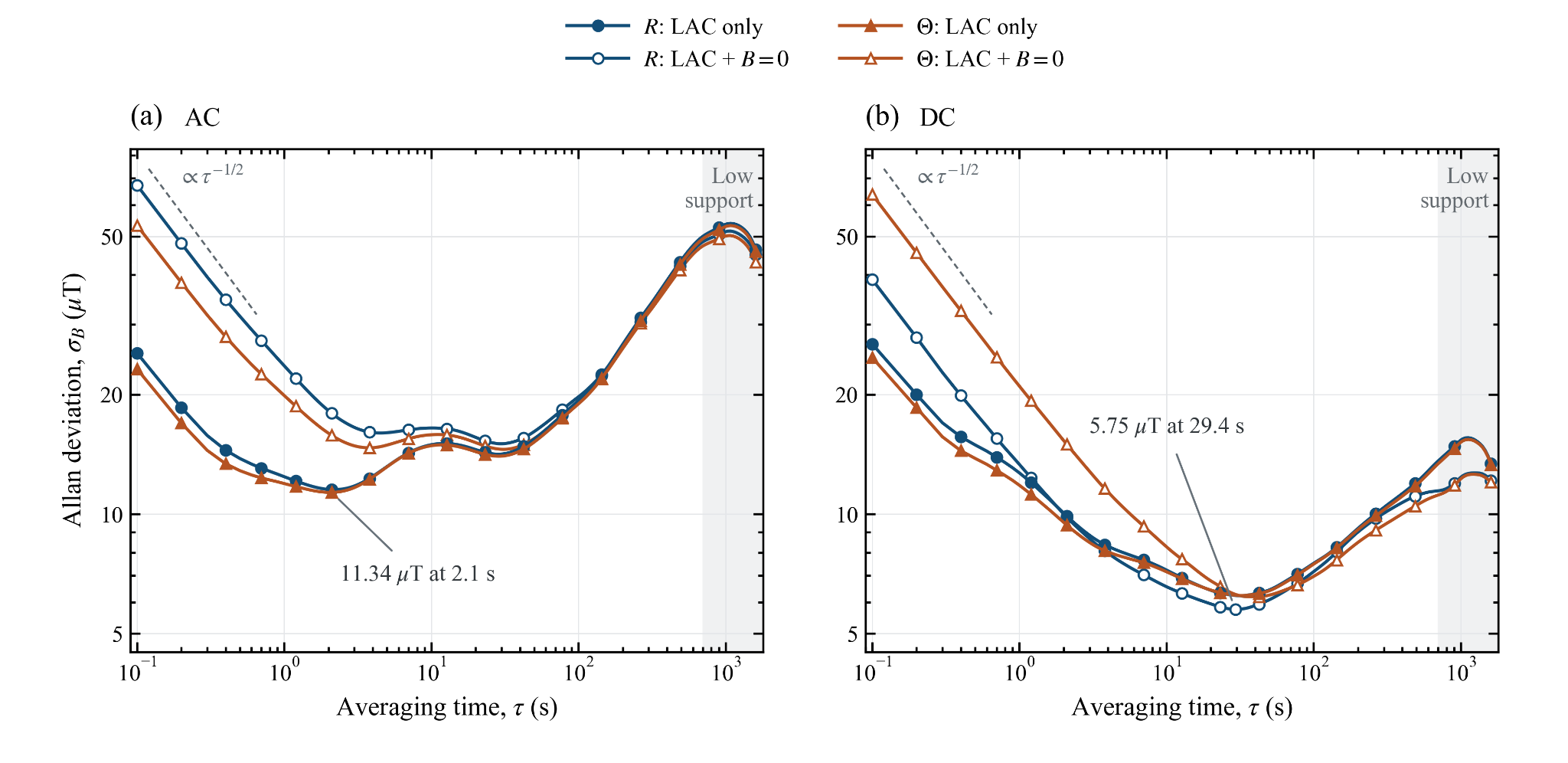}
\caption{Overlapping Allan deviations of the AC and DC measurements. Blue circles denote $R$ and orange triangles denote $\Theta$. Filled markers use only LAC landmarks, and open markers also include zero field. At long averaging times fewer effectively independent averages remain. The dashed guides in both panels show the $\tau^{-1/2}$ dependence for white noise. Panel (a) shows how the rms amplitude of the $50\,\mathrm{Hz}$ field fluctuates with averaging time. For a sinusoid, the corresponding fluctuations in peak amplitude are $\sqrt{2}$ times larger.}
\label{si-fig:allan}
\end{figure}

Its square root, $\sigma_B(\tau)$, is expressed in field units. We timed each record using either extrema in $R$ or zero crossings of the residual phase $\Theta$. For each readout, we used either the ESLAC crossings alone (labelled LAC only in the figures) or those same crossings together with the zero-field landmark. A zero of $\Theta$ marks an optical event and can occur at either field. Figure~\ref{si-fig:allan} compares all four reconstructions for AC and DC. Main Fig.~4 shows the two ESLAC-only AC reconstructions. The separate GSLAC demonstration in Fig.~\ref{si-fig:cycles} was outside this stability measurement.

In this stability record the four ESLAC crossings already determined both field quantities. Adding the zero-field crossings increased the short-time Allan deviation and the noise in the $1$--$4\,\mathrm{Hz}$ band. The field changed fastest near zero, so a given timing error there corresponded to a larger field error. At longer averaging times, including zero field gave the lowest DC Allan deviation for $R$.

The minimum shown for AC is $11.34\,\mu\mathrm{T}$ on the rms-amplitude scale ($16.03\,\mu\mathrm{T}$ in peak-amplitude units), at $2.1\,\mathrm{s}$ using $\Theta$ and ESLAC alone. For DC the minimum is $5.75\,\mu\mathrm{T}$ at $29.4\,\mathrm{s}$ using $R$ with the zero-field landmark. The rise at longer averaging times is consistent with slow drift and other systematic effects in the measurement setup. Time-dependent distortion of the AMP30 drive is a likely major contributor, although its contribution has yet to be quantified.

\section{Spectral noise of the reconstructed fields}\label{si-sec:asd}
We use the amplitude spectral density (ASD) to see which fluctuation frequencies contribute most to the measured field noise. The ASD is the square root of the one-sided power spectral density $S_B(f)$ and has units of $\mathrm{T}/\sqrt{\mathrm{Hz}}$. Integrating its square over a frequency band gives the field variance in that band. Here $f$ is the frequency at which the reconstructed AC amplitude or DC offset fluctuates. The underlying transformer field oscillates at $50\,\mathrm{Hz}$.

\begin{figure}[H]
\centering\includegraphics[width=.94\linewidth]{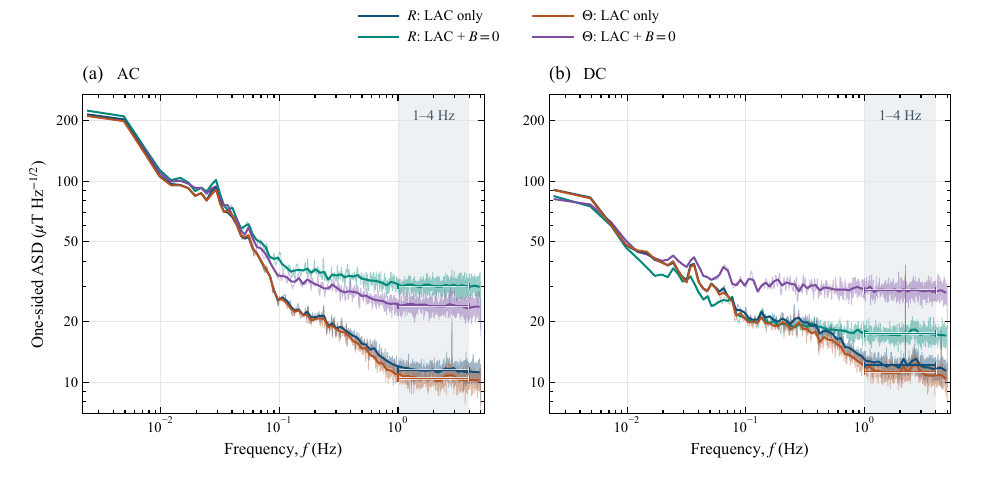}
\caption{One-sided amplitude spectral densities for the four reconstructions of the AC amplitude and DC offset. All curves are solid. Dark blue and burnt orange denote LAC-only reconstruction from $R$ and $\Theta$, respectively. Teal and violet denote the same readouts with zero-field landmarks included. Horizontal segments with end ticks show the constant fits. The shaded $1$--$4\,\mathrm{Hz}$ band is comparatively flat. Both records exhibit excess noise at lower frequencies. Panel (a) shows the noise spectrum of the rms amplitude of the $50\,\mathrm{Hz}$ field. Panel (b) shows the noise spectrum of the DC offset magnitude.}
\label{si-fig:asd}
\end{figure}

To estimate $S_B(f)$ by Welch averaging~\cite{si-welch1967}, we divide each $10\,\mathrm{Hz}$ field record into overlapping segments, apply a window to each segment, calculate its power spectrum and average the spectra. Taking the square root gives the curves in Fig.~\ref{si-fig:asd}, up to the Nyquist frequency of $5\,\mathrm{Hz}$. We compare noise levels in the nearly flat $1$--$4\,\mathrm{Hz}$ band.

For the ESLAC-only DC measurement, the Allan deviation at $1\,\mathrm{s}$ was $12.70\,\mu\mathrm{T}$ for $R$ and $11.82\,\mu\mathrm{T}$ for $\Theta$. Weighting the DC noise spectra for the same averaging time gives $12.79$ and $11.90\,\mu\mathrm{T}$, respectively. In both readouts, fluctuations below $1\,\mathrm{Hz}$ account for about 94\% of the mean-square difference between consecutive one-second averages. Most of the variation between these averages therefore comes from frequencies below the band used to quote the white-noise level.

\begin{table}[H]
\caption{Median ASD in the $1$--$4\,\mathrm{Hz}$ band in $\mu\mathrm{T}/\sqrt{\mathrm{Hz}}$. The AC levels quoted in main Fig.~4, $11.46\,\mu\mathrm{T}/\sqrt{\mathrm{Hz}}$ for $R$ and $10.44\,\mu\mathrm{T}/\sqrt{\mathrm{Hz}}$ for the residual phase, are constant fits over the band.}
\label{si-tab:asd}\centering
\begin{ruledtabular}
\begin{tabular}{llcc}
Observable & Landmarks & AC rms ($\mu\mathrm{T}/\sqrt{\mathrm{Hz}}$) & DC ($\mu\mathrm{T}/\sqrt{\mathrm{Hz}}$)\\
\hline
Amplitude & LAC and zero field & 30.2 & 17.4\\
Phase & LAC and zero field & 23.9 & 28.5\\
Amplitude & LAC only & 11.4 & 12.1\\
Phase & LAC only & 10.4 & 11.2\\
\end{tabular}
\end{ruledtabular}
\end{table}

\begingroup
\let\SupplementOriginalLabel\label
\let\SupplementOriginalRef\ref
\def\label#1{\SupplementOriginalLabel{si-#1}}
\def\ref#1{\SupplementOriginalRef{si-#1}}

\endgroup

\end{document}